%% file: MT_recorded_crossing_measure-manuscript.tex
\documentclass[10pt,journal,letterpaper]{IEEEtran}
\usepackage[T1]{fontenc}
\usepackage{mathtools,amssymb,amsfonts,amsthm}
\usepackage{graphicx,overpic}
\usepackage{textcomp,nicefrac}
\usepackage{bm}
\usepackage{microtype}
\usepackage{needspace}
\usepackage[hyphens]{url}
\usepackage[hidelinks]{hyperref}

\DeclareFontShape{T1}{ptm}{m}{scit}{<->ssub * ptm/m/it}{}

\newtheorem{definition}{Definition}
\newtheorem{lemma}{Lemma}

\newtheorem{theorem}{Theorem}

\newcounter{thmpart}[theorem]
\renewcommand{\thethmpart}{\roman{thmpart}}
\newcounter{corpart}[corollary]

\newcounter{figurepanel}[figure]

\theoremstyle{remark}

\theoremstyle{plain}

\newcommand{\R}{\mathbb{R}}

\newcommand{\Prob}{\mathbb{P}}
\newcommand{\Exp}{\mathbb{E}}

\begin{document}
\bstctlcite{IEEE:BSTcontrol}
\setlength{\abovedisplayskip}{5.25pt}
\setlength{\belowdisplayskip}{\abovedisplayskip}
\setlength{\abovedisplayshortskip}{\abovedisplayskip}
\setlength{\belowdisplayshortskip}{\abovedisplayskip}
\raggedbottom
\clubpenalty=10000
\widowpenalty=10000
\displaywidowpenalty=10000
\interdisplaylinepenalty=10000
\setlength{\emergencystretch}{5em}

\title{Multi-Threshold Sampling: Distribution of the Recorded Crossing Measure and Precision Bounds for Parameter Estimation}

\author{Ao Qiu and Qingguo Xie
  \thanks{This work was supported in part by the National Natural Science Foundation of China under Grant 625B2079, Grant 61927801, Grant 62250002, and Grant 62050288. \textit{(Corresponding author: Qingguo Xie.)}}%
  \thanks{Ao Qiu is with the Department of Biomedical Engineering, Huazhong University of Science and Technology, Wuhan 430074 China (e-mail: aqiu@hust.edu.cn).}%
  \thanks{Qingguo Xie is with the Department of Biomedical Engineering, Huazhong University of Science and Technology, Wuhan 430074 China; with the Wuhan National Laboratory for Optoelectronics, Wuhan 430074 China; and with the Department of Electronic Engineering and Information Science, University of Science and Technology of China, Hefei 230026 China (e-mail: qgxie@hust.edu.cn).}}

\maketitle

\begin{abstract}
Multi-threshold sampling records when and in which direction a signal crosses prescribed levels. How precisely can the full record determine signal parameters? Building on our analysis of first recorded crossing times, we derive the law of the recorded crossing measure and conditional Cram\'er--Rao bounds for locally unbiased estimation of parameters and their functions. Identifying the initial threshold levels yielding each record gives an explicit probability formula and a finite-dimensional approximation converging in total variation. We prove convergence of a variational approximation to Fisher information based on nearby record laws. With four thresholds per channel at the level chosen to limit false triggers, our main score fit detects no gain in waveform onset difference estimation over first recorded crossing times. For energy estimation in the continuous biexponential--Gaussian model, we fix the windows and quantization grid as in our experiments and vary only the mean total detected photon count. With uniformly spaced thresholds, the energy resolution bound given recording approaches the unconditional photon count bound in the observation window. Convergence is uniform over positive dead times but slower than any inverse power of the threshold count. These results guide threshold and readout choices for timing and energy measurements.
\end{abstract}


\section{Introduction}
\label{sec:introduction}

Multi-threshold sampling records crossing times and directions at prescribed levels~\cite{xie2005new,sayiner1996level,kim2009multi}. Replacing uniform time sampling~\cite{shannon1949communication} with comparators and time-to-digital converters~\cite{xi2013fpga} can reduce power consumption~\cite{palka2017multichannel}. Applications include oil well logging~\cite{zhao2023fpga}, photon-counting X-ray imaging~\cite{zhang2024feasibility}, and positron emission tomography~\cite{kim2009multi}.

Estimation precision depends on threshold levels~\cite{rzepka2017bandwidth,xie2009potentials,deng2017threshold} and which crossings are retained. We previously modeled the signal and sampler, derived the joint law of first recorded crossing times~\cite{qiu2026sampling}, and used it to bound the precision of waveform onset difference estimates~\cite{qiu2026difference}. Identifiability concerns whether distinct parameters induce distinct record laws~\cite{qiu2026identifiability}. Here we ask how much precision later crossings and direction marks add.

We compute the probability of each record by finding the initial threshold levels yielding it given the signal, noise increments, and jitter draws. We bound the total variation error of a finite-dimensional approximation and derive conditional Cram\'er--Rao bounds. Fixed statistics give information bounds~\cite{stein2016measurement}. Optimizing over record functions recovers conditional Fisher information from nearby laws for differentiable record probabilities, even with changing support.

We study timing and energy estimation in scintillation detectors~\cite{kim2009multi,deng2013empirical}. Under the assumptions of Supplemental Section~\ref*{si-sec:supp_energy}, distributions of first recorded crossing times at dense levels given the signal path determine the photon count almost surely (Supplemental Lemma~\ref*{si-lem:supp_count}). The proof uses analyticity in level and separation by the quantization grid (Supplemental Lemmas~\ref*{si-lem:supp_voltage} and~\ref*{si-lem:supp_separation}).

\section{Distribution of the Recorded Crossing Measure}
\label{sec:recorded_crossing_distribution}

For the sampler of~\cite[Def.~5]{qiu2026sampling}, let \(P_\Xi\) denote the law of the recorded crossing measure \(\Xi\). At threshold \(n\in[N]\triangleq\{1,\ldots,N\}\), times and direction marks form pairs \((t,\sigma)\) in
\[
  \mathcal E=(W\cap\Delta\mathbb Z)\times\{-1,+1\},
\]
where \(W\) is the recording window and \(\Delta\) the quantization step. Let \(\mathcal S\) be the finite set of records \(\xi=(\xi_n)_{n=1}^N\), where each \(\xi_n\subseteq\mathcal E\) may be empty and successive times differ by at least the dead time \(\tau_{\mathrm{dead}}>0\).

Let \(\nu_n\) count timed crossings in \(\mathcal E\) at threshold \(n\) before selection, with multiplicities~\cite{last2018lectures}. In time order, with \(-1\) first in ties, retain the first point and each subsequent point at least \(\tau_{\mathrm{dead}}\) after the last retained one. For \(e=(g,\sigma)\in\mathcal E\), put
\begin{equation}
  \begin{aligned}
    H(e)&=\{(t,\sigma')\in\mathcal E:g\le t<g+\tau_{\mathrm{dead}},\\
        &\hphantom{=\{(t,\sigma')\in\mathcal E:}t=g\Rightarrow\sigma'\ge\sigma\},\\
    \mathcal E_{\xi_n}&=\mathcal E\setminus\bigcup_{e\in\xi_n}H(e).
  \end{aligned}
  \label{eq:record_forbidden}
\end{equation}

\begin{lemma}[Selection of a specified record]
\label{lem:record_selection}
Selection at threshold \(n\) returns \(\xi_n\) if and only if
\begin{equation}
  \nu_n(\mathcal E_{\xi_n})=0,\qquad \nu_n(\{e\})\ge1\quad(e\in\xi_n).
  \label{eq:record_test}
\end{equation}
\end{lemma}

\begin{proof}
Each retained point is an atom of \(\nu_n\), and each discarded atom lies in \(H(e)\) for some retained \(e\). Conversely, \eqref{eq:record_test} makes the first point \(e\) of nonempty \(\xi_n\) the first atom. The sets \(H(e)\) are disjoint by the dead time constraint. Removing the atoms in \(H(e)\) leaves~\eqref{eq:record_test} valid for the remaining list. Induction applies since \(\mathcal E_{\varnothing}=\mathcal E\).
\end{proof}

As in~\cite[Th.~1]{qiu2026sampling}, write \(\widetilde V_n=V_n+\eta_n\) with nominal level \(V_n\) and i.i.d. threshold noise paths \(\bm\eta=(\eta_n)_{n=1}^N\) independent of \(Y\). All paths are right-continuous with left limits. On \(\mathcal T=[T_-,T_+]\) put
\[
  D_n(s)=\eta_n(s)-\eta_n(T_-),\qquad X_n=Y-D_n.
\]
Thus \(Y-\widetilde V_n=X_n-\widetilde V_n(T_-)\). At level \(z\), the comparison state is \(\operatorname{sgn}(X_n-z)\). An interior time is an analog crossing if the left, point, and right states are not all equal. Its mark is half the difference between the right and left states.

When the state is constant on the open pieces of a finite partition~\cite[(5)]{qiu2026sampling}, let \(s_{n,k}^{\sigma}(z)\) be the time of the \(k\)-th crossing with mark \(\sigma=\pm1\), or \(+\infty\) if absent. Elsewhere use the jointly measurable extension in the proof of Theorem~\ref{thm:record_law}.

Let the \(J_{n,k}^{\sigma}\) be independent draws from \(P_J\), independent of \((Y,\bm\eta)\), with the same draw for each triple \((n,\sigma,k)\) at all levels. Put \(r_\Delta(v)=\Delta\lfloor v/\Delta+1/2\rfloor\) and \(r_\Delta(+\infty)=+\infty\). For \(e=(g,\sigma)\in\mathcal E\), define
\begin{equation}
  \mathcal U_{n,e}=\bigcup_{k\ge1}
    \left\{z:r_\Delta\bigl(s_{n,k}^{\sigma}(z)+J_{n,k}^{\sigma}\bigr)=g\right\}.
  \label{eq:record_timed_levels}
\end{equation}
For positive dead time, multiplicities of identical timed crossings do not affect selection. Applying Lemma~\ref{lem:record_selection} to \(\{e\in\mathcal E:z\in\mathcal U_{n,e}\}\) gives the levels yielding \(\xi_n\),
\begin{equation}
  \mathcal V_n(\xi_n)=
  \left(\bigcap_{e\in\xi_n}\mathcal U_{n,e}\right)
  \setminus\bigcup_{e\in \mathcal E_{\xi_n}}\mathcal U_{n,e},
  \label{eq:record_levels}
\end{equation}
where the empty intersection is \(\R\).

\Needspace{3\baselineskip}
Let \(\kappa\) be a regular conditional distribution kernel for \(\eta_n(T_-)\) given \(D_n\), common to all \(n\)~\cite[Thm.~5.3]{kallenberg1997foundations}. For \(B\subseteq\R\), write \(B-V_n=\{z-V_n:z\in B\}\).

\Needspace{7\baselineskip}
\begin{theorem}[Distribution of the recorded crossing measure]
\label{thm:record_law}
Let \(Y\) and the sampler be as in~\cite[Defs.~1 and~5]{qiu2026sampling}. For every \(\xi=(\xi_1,\ldots,\xi_N)\in\mathcal S\),
\begin{equation}
  P_\Xi(\{\xi\})=\Exp\left[\prod_{n=1}^N
    \kappa\bigl(D_n,\mathcal V_n(\xi_n)-V_n\bigr)\right].
  \label{eq:record_law}
\end{equation}
\end{theorem}

\begin{proof}
For the measurable extension of \(s_{n,k}^{\sigma}(z)\), fix \(k\ge1\) and \(\sigma=\pm1\). Consider rational times
\[
  T_-<\ell_1<r_1<\cdots<\ell_k<r_k<T_+
\]
such that, for each \(j\),
\[
  \sigma(X_n(\ell_j)-z)<0<\sigma(X_n(r_j)-z)
\]
and \(X_n=z\) on no open subinterval of \((\ell_j,r_j)\). Take \(s_{n,k}^{\sigma}(z)=\inf r_k\) over these choices, with \(\inf\varnothing=+\infty\). By right continuity, equality on an open interval is detected by equality at all rationals in some open subinterval with rational endpoints. Thus the infimum is jointly measurable in \(X_n,z\).

Under the finite partition condition~\cite[(5)]{qiu2026sampling}, let \(s\) be the infimum of times in \((\ell_j,r_j]\) with state \(\sigma\). Strict signs persist to the right, so \(s>\ell_j\) and the right state at \(s\) is \(\sigma\). The left state is \(-\sigma\) since no interval of equality intervenes. Thus the disjoint intervals give at least \(k\) crossings marked \(\sigma\) by \(r_k\). Conversely, rational endpoints can enclose the first \(k\) such crossings arbitrarily closely. This proves the claimed interpretation.

Given \(Y,\bm\eta\), assigning jitter by rank within threshold and mark preserves the record law since distinct crossings receive independent draws from \(P_J\). Only marks \(\pm1\) contribute. At the realized levels, \eqref{eq:record_timed_levels} tests for a timed crossing at \(e\). Thus by Lemma~\ref{lem:record_selection} and~\eqref{eq:record_levels}, the event of recording \(\xi\) agrees almost surely under this construction with
\[
  \bigcap_{n=1}^N\{\widetilde V_n(T_-)\in\mathcal V_n(\xi_n)\}.
\]

Countable set operations give joint measurability of the membership indicators in~\eqref{eq:record_timed_levels} and~\eqref{eq:record_levels} in \(Y,D_n\), the draws, and \(z\). Conditioning on \(Y\), all \(D_n\), and the draws fixes the amplitude sets. By independence, the conditional law of \((\eta_n(T_-))_{n=1}^N\) is
\[
  \bigotimes_{n=1}^N\kappa(D_n,\cdot).
\]
By~\cite[Def.~5]{qiu2026sampling}, this kernel almost surely gives full mass to admissible initial values, so the extension off the finite partition event is immaterial. Integrating and averaging gives~\eqref{eq:record_law}.
\end{proof}

Supplemental Corollary~\ref*{si-cor:supp_first_recorded} uses Theorem~\ref{thm:record_law} to recover the kernel formula for the joint cumulative distribution function (CDF) of first recorded crossing times in~\cite[Supplemental Cor.~4]{qiu2026sampling} without the additional path regularity assumptions.

Analog crossing counts need not be bounded across levels. A finite mesh reduces the amplitude sets to finite unions of intervals and singletons.

For integer \(m\ge2\), take a uniform time mesh with spacing \(h_m=(T_+-T_-)/2^m\) and interior points \(u_i=T_-+ih_m\), \(1\le i\le L=2^m-1\). At threshold \(n\), write
\[
  q_n(t)=\operatorname{sgn}\bigl(Y(t)-\widetilde V_n(t)\bigr),\qquad
  a_i=q_n(u_i).
\]
Edge \(i\) joins \(u_i\) to \(u_{i+1}\). The edge jitters \(\bm J_n^*=(J^*_{n,i})_{1\le i<L}\) are independent across all edges and thresholds, with law \(P_J\), and independent of \((Y,\bm\eta)\).

\begin{definition}[Finite-dimensional approximation]
\label{def:record_grid}
At threshold \(n\), for each maximal run of consecutive indices \(i,\ldots,j\) with \(a_k\ne a_{k+1}\) for \(i\le k\le j\), put \(\sigma=(a_{j+1}-a_i)/2\). If \(|\sigma|=1\), form the pair
\begin{equation}
  \bigl(r_\Delta(u_{i+1}+J^*_{n,i}),\,\sigma\bigr).
  \label{eq:record_run}
\end{equation}
Restrict the pairs to \(\mathcal E\) and apply selection at each threshold to obtain \(\Xi_m\) with distribution \(P_{\Xi_m}\).
\end{definition}

To use only interior mesh points, take \(u_1\) as reference and set
\[
  \begin{aligned}
    D_{n,i}&=D_n(u_i)-D_n(u_1)=\eta_n(u_i)-\eta_n(u_1),\\
    x_{n,i}&=Y(u_i)-D_{n,i}=X_n(u_i)+D_n(u_1).
  \end{aligned}
\]
Let \(\kappa_m\) be a regular conditional distribution kernel for \(\eta_n(u_1)\) given \(\bm D_n=(D_{n,i})_{i=1}^L\), common to all \(n\). Thus \(a_i=\operatorname{sgn}(x_{n,i}-\widetilde V_n(u_1))\).

To construct the amplitude sets, we reuse one jitter draw per maximal strictly monotone segment of \((x_{n,i})_{i=1}^L\). Let \(M_n\) count these segments. Each consists of consecutive edges on which \(x_{n,i+1}-x_{n,i}\) has the same nonzero sign. On a segment starting at edge \(p\), put
\[
  g_{n,i}^*=r_\Delta(u_{i+1}+J^*_{n,p})
\]
for each edge \(i\) of the segment. In Definition~\ref{def:record_grid}, replace \(a_i\) by \(\operatorname{sgn}(x_{n,i}-z)\) and the pair in~\eqref{eq:record_run} by \((g_{n,i}^*,\sigma)\). With \(\bm J_n^*\) fixed, let \(\mathcal V_n^{(m)}(\xi_n)\) be the set of levels \(z\) yielding \(\xi_n\).

By Lemma~\ref{lem:record_selection}, it suffices to test membership in \(\mathcal E_{\xi_n}\) and in each \(\{e\}\), \(e\in\xi_n\). Treat the first and last edges of each segment as individual groups. Partition the interior edges into maximal consecutive groups on which membership of \((g_{n,i}^*,\sigma)\) in each of these sets is constant for each \(\sigma=\pm1\). Let \(\mathcal P_n(\xi_n)\) be the partition of \(\R\) into open intervals and singletons induced by the distinct endpoint levels of these groups. Write \(\Exp_{\bm J_n^*}\) for expectation over \(\bm J_n^*\) given \((Y(u_i))_{i=1}^L\) and \(\bm D_n\).

For each threshold, list all analog crossing times, regardless of mark, together with \(T_-\) and \(T_+\) in increasing order. Let \(D_*\) be the minimum spacing in these lists and \(B_*\) the minimum distance \(r_\Delta(v)+\Delta/2-v\) to the right cell boundary over times \(v\) after jitter for marks \(\pm1\). Take \(\min\varnothing=+\infty\). Write
\[
  d_{\mathrm{TV}}(P,Q)=\sup_B|P(B)-Q(B)|
\]
for total variation distance, with \(B\) ranging over measurable sets.

\begin{theorem}[Finite-dimensional approximation of the distribution]
\label{thm:record_grid_law}
Under the assumptions of Theorem~\ref{thm:record_law}, for every \(m\ge2\) and \(\xi\in\mathcal S\),
\begin{equation}
  P_{\Xi_m}(\{\xi\})=\Exp\left[\prod_{n=1}^N
    \kappa_m\bigl(\bm D_n,\mathcal V_n^{(m)}(\xi_n)-V_n\bigr)\right].
  \label{eq:record_grid_law}
\end{equation}
Each \(\mathcal V_n^{(m)}(\xi_n)\) is a union of elements of \(\mathcal P_n(\xi_n)\), with
\begin{equation}
  \Exp_{\bm J_n^*}[|\mathcal P_n(\xi_n)|]\le
  \min\{2L+1,\,6M_n+6|\xi_n|+7\}.
  \label{eq:record_partition_size}
\end{equation}
As \(m\to\infty\),
\begin{equation}
  d_{\mathrm{TV}}(P_{\Xi_m},P_\Xi)
  \le \Prob\{\min(D_*/2,B_*)\le h_m\}\to 0.
  \label{eq:record_mesh_error}
\end{equation}
\end{theorem}

\begin{proof}
Flat edges have no state change. A strictly monotone segment has at most two changes, consecutive if there are two. Thus distinct runs start in distinct segments. Given \(Y,\bm\eta\), the runs at \(\widetilde V_n(u_1)\) are fixed. Under both assignments, distinct runs with \(|\sigma|=1\) receive independent draws from \(P_J\), yielding the same \(P_{\Xi_m}\).

Finite comparisons, quantization, and sorting determine the partition measurably and give joint measurability of membership in \(\mathcal V_n^{(m)}(\xi_n)\) in mesh values, draws, and \(z\). Given the mesh values of \(Y\), all \(\bm D_n\), and all \(\bm J_n^*\), these sets are fixed and the \(\eta_n(u_1)\) are conditionally independent with laws \(\kappa_m(\bm D_n,\cdot)\). Integrating as in Theorem~\ref{thm:record_law} gives~\eqref{eq:record_grid_law}.

On each open interval of \(\mathcal P_n(\xi_n)\), every group has fixed nonzero endpoint states. By strict monotonicity, a group contains a change exactly when these states differ. Since the first and last edges stand alone, all runs spanning adjacent segments are fixed. If an interior group contains a change, no other edge of that segment outside the group can change state. The unchanged first and last edges thus separate this run from other segments.

If \(z\) equals the value at a node strictly inside such a group, \((-\sigma,0,\sigma)\) gives one run with mark \(\sigma\). Both changing edges lie in the group, so the tests in~\eqref{eq:record_test} agree with those at neighboring levels. Thus membership in \(\mathcal V_n^{(m)}(\xi_n)\) is constant throughout the open interval, even for an atom of \(\kappa_m(\bm D_n,\cdot)\) at \(z-V_n\). Evaluating the singletons separately gives
\[
  \kappa_m\bigl(\bm D_n,\mathcal V_n^{(m)}(\xi_n)-V_n\bigr)
  =\sum_{\substack{I\in\mathcal P_n(\xi_n)\\ I\subseteq\mathcal V_n^{(m)}(\xi_n)}}
    \kappa_m(\bm D_n,I-V_n).
\]

The first and last edges of each segment contribute at most four endpoint levels. Consecutive segments share an endpoint level even if flat edges separate them. Thus these edges contribute at most \(3M_n+1\) distinct levels in all. If \(M_n=0\), the partition consists of \(\R\) alone.

For both marks together, the tests in~\eqref{eq:record_test} for \((r_\Delta(v),\sigma)\) have at most \(3|\xi_n|+2\) possible boundaries in \(v\). These lie among the endpoints of \(r_\Delta^{-1}(W)\), if any, and, for each \((g,\sigma')\in\xi_n\), the endpoints of the cell of \(g\) and the left endpoint of the first cell with quantized time at least \(g+\tau_{\mathrm{dead}}\).

For consecutive interior edges \(i-1,i\) of one segment, let \(b_i(j)\) indicate a group change at jitter \(j\). This requires a boundary in \((u_i+j,u_{i+1}+j]\). For a common test value \(j\) across segments these intervals are disjoint, so \(\sum_i b_i(j)\le 3|\xi_n|+2\). The actual segment draws are independent with common law \(P_J\). For the number \(k\) of distinct endpoint levels, linearity of expectation gives
\[
  \begin{aligned}
    \Exp_{\bm J_n^*}[k]
    &\le 3M_n+1+\int\sum_i b_i(j)\,P_J(\mathrm dj)\\
    &\le 3M_n+3|\xi_n|+3.
  \end{aligned}
\]
Since \(|\mathcal P_n(\xi_n)|=2k+1\) and \(k\le L\), this proves~\eqref{eq:record_partition_size}.

For fixed crossing counts, ordered crossing times and marks are measurable~\cite[Supplemental Sec.~II]{qiu2026sampling}. Countably many count vectors suffice, so \(D_*,B_*\) are measurable. Given \(Y,\bm\eta\), couple \(\Xi_m,\Xi\)~\cite{thorisson2000coupling} by matching jitter draws in order within threshold and mark \(\pm1\) for runs and crossings. Both conditional laws are preserved.

On \(D_*>2h_m\), at least two consecutive mesh points with equal state separate successive crossing times, so distinct crossings give separate runs when detected. At \(s\), the mesh captures both one-sided states and, if sampled, \(q_n(s)\) between them. An unsampled isolated contact gives no change. Otherwise the run endpoints give the one-sided states. Thus runs with \(|\sigma|=1\) correspond exactly to crossings marked \(\pm1\), with matching marks and \(s\le u_{i+1}\le s+h_m\).

If also \(B_*>h_m\), paired times quantize identically, so \(\Xi_m=\Xi\) after selection in \(W\). This gives the bound in~\eqref{eq:record_mesh_error}. The lists are finite almost surely and the cells exclude their right endpoints, so \(D_*,B_*>0\) almost surely, proving convergence.
\end{proof}

\section{CRB for Parameter Estimation}
\label{sec:precision_bounds}

Let \(Y_{\bm\theta}\) and a fixed sampler satisfy the assumptions of Theorem~\ref{thm:record_law} on an open \(\Theta\subseteq\R^p\). Denote the record probabilities in~\eqref{eq:record_law} and~\eqref{eq:record_grid_law} by \(q_\xi(\bm\theta)\) and \(q_{m,\xi}(\bm\theta)\), respectively. We omit \(\bm\theta\) at the point of interest. We seek the Cram\'er--Rao bound (CRB)~\cite{lehmann1998theory,stoica2001parameter} for estimating \(g(\bm\theta)\in\R\) from one record.

Fix \(\mathcal A\subseteq\mathcal S\), \(R=\{\Xi\in\mathcal A\}\), \(r=\Prob(R)=\sum_{\xi\in\mathcal A}q_\xi\). Taking all records or only nonempty ones gives the unconditional bound or the bound given recording. For \(\xi\in\mathcal A\), when defined,
\[
  p_\xi=\frac{q_\xi}{r},\qquad
  p_{m,\xi}=\frac{q_{m,\xi}}{\sum_{\zeta\in\mathcal A}q_{m,\zeta}}.
\]
Local unbiasedness means that the conditional bias given \(R\) and its gradient vanish at the parameter value of interest.

The Fisher information matrix given \(R\) is the second moment of the conditional score~\cite{routtenberg2016estimation}. To recover this score on records with \(p_\xi>0\), we maximize the functional
\[
  \mathcal L_R(\bm f)=\sum_{\xi\in\mathcal A}
  \bigl(2\bm f(\xi)^{\mathsf T}\nabla p_\xi-p_\xi\lVert\bm f(\xi)\rVert^2\bigr)
\]
defined for \(\bm f:\mathcal A\to\R^p\) whenever the derivatives exist. Write \(\lVert\bm f\rVert_\infty=\max_{\xi\in\mathcal A}\lVert\bm f(\xi)\rVert\), with the Euclidean norm on \(\R^p\).

\begin{theorem}[Fisher information and CRB from the recorded crossing measure]
\label{thm:record_crb}
Suppose \(r>0\) and that \(g\) and all \(q_\xi\) are differentiable at \(\bm\theta\).

\refstepcounter{thmpart}\label{part:record_information}%
\textup{(\thethmpart) Fisher information.} The information matrix for \(\bm\theta\) from \(\Xi\) given \(R\) is
\begin{equation}
  \mathcal J_R
  =\frac1r\sum_{\substack{\xi\in\mathcal A\\q_\xi>0}}
    \frac{\nabla q_\xi\nabla q_\xi^{\mathsf T}}{q_\xi}
    -\frac{\nabla r\nabla r^{\mathsf T}}{r^2}.
  \label{eq:record_information}
\end{equation}
Every maximizer \(\bm f_*\) of \(\mathcal L_R\) agrees with the conditional score wherever \(p_\xi>0\) and satisfies
\[
  \mathcal J_R=\Exp[\bm f_*(\Xi)\bm f_*(\Xi)^{\mathsf T}\mid R],
  \quad \max_{\bm f}\mathcal L_R(\bm f)=\operatorname{tr}\mathcal J_R.
\]

\refstepcounter{thmpart}\label{part:record_information_grid}%
\textup{(\thethmpart) Finite-dimensional approximation.} For each sufficiently small \(\delta>0\), choose \(m=m(\delta)\) so that the upper bound in~\eqref{eq:record_mesh_error} is at most \(\delta^2\) at \(\bm\theta\) and at \(\bm\theta\pm\delta\bm e_j\) for each coordinate vector \(\bm e_j\). Put
\begin{equation}
  (\bm d_{\delta,\xi})_j=
  \frac{p_{m,\xi}(\bm\theta+\delta\bm e_j)
       -p_{m,\xi}(\bm\theta-\delta\bm e_j)}{2\delta}.
  \label{eq:record_probability_gradient}
\end{equation}
Let \(\mathcal L_{R,\delta}\) be \(\mathcal L_R\) with \((p_\xi,\nabla p_\xi)\) replaced by \((p_{m,\xi},\bm d_{\delta,\xi})\). If \(\bm f_\delta\) maximizes \(\mathcal L_{R,\delta}\) over \(\lVert\bm f\rVert_\infty\le\delta^{-1/2}\), then, as \(\delta\downarrow0\),
\begin{equation}
  \mathcal J_{R,\delta}\triangleq
  \sum_{\xi\in\mathcal A}p_{m,\xi}\bm f_\delta(\xi)\bm f_\delta(\xi)^{\mathsf T}
    \longrightarrow\mathcal J_R.
  \label{eq:record_information_grid}
\end{equation}
For any feasible \(\widehat{\bm f}_\delta\), let \(\widehat{\mathcal J}_{R,\delta}\) be the corresponding matrix in~\eqref{eq:record_information_grid}. If \(\mathcal L_{R,\delta}(\bm f_\delta)-\mathcal L_{R,\delta}(\widehat{\bm f}_\delta)\le\varepsilon\), then
\[
  \lVert\widehat{\mathcal J}_{R,\delta}-\mathcal J_{R,\delta}\rVert_{\mathrm{op}}
  \le 2\sqrt{\varepsilon\operatorname{tr}\widehat{\mathcal J}_{R,\delta}}+\varepsilon.
\]
Thus \(\widehat{\mathcal J}_{R,\delta}\to\mathcal J_R\) as \(\delta,\varepsilon\downarrow0\).

\refstepcounter{thmpart}\label{part:record_crb}%
\textup{(\thethmpart) CRB.} A locally unbiased estimator of \(g(\bm\theta)\) from \(\Xi\) given \(R\) exists if and only if \(\nabla g\in\operatorname{range}(\mathcal J_R)\). In this case the variance CRB is
\begin{equation}
  \mathrm{CRB}_R(g)=\nabla g^{\mathsf T}\mathcal J_R^\dagger\nabla g,
  \label{eq:record_crb}
\end{equation}
where \(\dagger\) denotes the Moore--Penrose inverse. If \(\mathcal J_R\succ0\), both \(\mathcal J_{R,\delta}^{-1}\) and \(\widehat{\mathcal J}_{R,\delta}^{-1}\) converge to \(\mathcal J_R^{-1}\) as \(\delta,\varepsilon\downarrow0\).
For \(0\prec\mathcal J_-\preceq\mathcal J_R\preceq\mathcal J_+\),
\[
  \nabla g^{\mathsf T}\mathcal J_+^{-1}\nabla g
  \le\mathrm{CRB}_R(g)\le
  \nabla g^{\mathsf T}\mathcal J_-^{-1}\nabla g.
\]
\end{theorem}

\begin{proof}
For \(\xi\in\mathcal A\), the conditional score is \(\bm s_\xi=\nabla q_\xi/q_\xi-\nabla r/r\) when \(q_\xi>0\). Set \(\bm s_\xi=\bm0\) otherwise. Since \(q_\xi\ge0\) and \(\bm\theta\) is interior, \(q_\xi=0\) implies \(\nabla q_\xi=\bm0\). Hence \(\nabla p_\xi=p_\xi\bm s_\xi\) throughout \(\mathcal A\). Summing gives \(\Exp[\bm s_\Xi\mid R]=\bm0\), and expanding \(\Exp[\bm s_\Xi\bm s_\Xi^{\mathsf T}\mid R]\) gives~\eqref{eq:record_information}.

Completing the square gives
\[
  \mathcal L_R(\bm f)=\operatorname{tr}\mathcal J_R-
  \sum_{\xi\in\mathcal A}p_\xi\lVert\bm f(\xi)-\bm s_\xi\rVert^2.
\]
This proves both claims about \(\mathcal L_R\).

Theorem~\ref{thm:record_grid_law} permits a common \(m\) at all \(2p+1\) points. At each, errors for \(\{\xi\}\) and \(\mathcal A\) are at most \(\delta^2\) by~\eqref{eq:record_mesh_error}. Since \(r\) is continuous and positive at \(\bm\theta\), conditioning gives \(O(\delta^2)\) errors, changing central differences by \(O(\delta)\). Hence \(\bm d_{\delta,\xi}\to\nabla p_\xi\) by differentiability.

The feasible set is compact and the maximization separates over records. For \(p_\xi>0\), the unconstrained maximizer \(\bm d_{\delta,\xi}/p_{m,\xi}\) tends to \(\bm s_\xi\) and is eventually feasible. For \(\mathcal Z=\{\xi\in\mathcal A:p_\xi=0\}\), \eqref{eq:record_mesh_error} gives \(\sum_{\xi\in\mathcal Z}q_{m,\xi}\le\delta^2\). Hence the contribution of \(\mathcal Z\) to~\eqref{eq:record_information_grid} has trace at most \(\delta/\sum_{\xi\in\mathcal A}q_{m,\xi}\to0\). This proves convergence since \(\mathcal A\) is finite.

The directional derivative of \(\mathcal L_{R,\delta}\) at \(\bm f_\delta\) toward \(\widehat{\bm f}_\delta\) is nonpositive. Expanding the quadratic therefore gives
\[
  \sum_{\xi\in\mathcal A}p_{m,\xi}
  \lVert\widehat{\bm f}_\delta(\xi)-\bm f_\delta(\xi)\rVert^2\le\varepsilon.
\]
For any unit vector \(\bm v\), the reverse triangle inequality in \(L^2\) with weights \(p_{m,\xi}\) gives
\[
  \left|\sqrt{\bm v^{\mathsf T}\widehat{\mathcal J}_{R,\delta}\bm v}
  -\sqrt{\bm v^{\mathsf T}\mathcal J_{R,\delta}\bm v}\right|\le\sqrt{\varepsilon}.
\]
Bounding either square root by the other plus \(\sqrt{\varepsilon}\) and squaring yields the operator norm bound with either matrix under the trace. Convergence follows from~\eqref{eq:record_information_grid}.

Differentiating the conditional mean shows that local unbiasedness of \(\widehat g\) is equivalent to
\[
  \Exp[\widehat g\mid R]=g,\qquad
  \Exp[(\widehat g-g)\bm s_\Xi\mid R]=\nabla g.
\]
Every vector in \(\ker\mathcal J_R\) is orthogonal to \(\bm s_\Xi\) almost surely given \(R\), hence also to \(\nabla g\). Conversely, if \(\nabla g\in\operatorname{range}(\mathcal J_R)\), both identities hold for
\[
  \widehat g_*=g+\nabla g^{\mathsf T}\mathcal J_R^\dagger\bm s_\Xi,
\]
with the coefficients and score function fixed at \(\bm\theta\), since \(\mathcal J_R\mathcal J_R^\dagger\nabla g=\nabla g\). Its conditional variance is~\eqref{eq:record_crb}. For any other locally unbiased \(\widehat g\), the two identities make \(\widehat g-\widehat g_*\) conditionally uncorrelated with \(\widehat g_*\), proving minimality. Inversion is continuous and order reversing on positive definite matrices.
\end{proof}

With known \(\nabla q_\xi\), use~\eqref{eq:record_information}. Otherwise choose \(m\) by~\eqref{eq:record_mesh_error} as in Theorem~\ref{thm:record_crb}(\ref{part:record_information_grid}). For fixed \(\bm f\) and positive conditioning probabilities, evaluate \(\mathcal L_{R,\delta}(\bm f)\) without enumeration by averaging \(\lVert\bm f(\Xi_m)\rVert^2\) at \(\bm\theta\) and \(f_j(\Xi_m)\) at \(\bm\theta\pm\delta\bm e_j\) given \(\Xi_m\in\mathcal A\). Use~\eqref{eq:record_information_grid} since zero probabilities can prevent convergence of the maximum to \(\operatorname{tr}\mathcal J_R\).

For an estimable coordinate, \eqref{eq:record_crb} gives \(\mathrm{CRB}_R(\theta_j)=(\mathcal J_R^\dagger)_{jj}\).

The mean signal energy over \(\mathcal T\) is
\begin{equation}
  \mu(\bm\theta)=\Exp\left[\int_{\mathcal T}Y_{\bm\theta}(t)\,\mathrm dt\right]
  =\int_{\mathcal T}\Exp[Y_{\bm\theta}(t)]\,\mathrm dt.
  \label{eq:mean_signal_energy}
\end{equation}
Right continuity and measurability at each fixed time give joint measurability. By~\cite[Def.~1]{qiu2026sampling}, \(\Exp\int_{\mathcal T}|Y_{\bm\theta}(t)|\,\mathrm dt\le (T_+-T_-)\Exp\lVert Y_{\bm\theta}\rVert_\infty<\infty\), so Fubini's theorem gives the equality. For differentiable \(\mu\) with \(\nabla\mu\in\operatorname{range}(\mathcal J_R)\), \eqref{eq:record_crb} gives its CRB.

\section{Numerical Experiments}
\label{sec:numerical_experiment}

\subsection{Experimental Setup}
\label{subsec:experimental_setup}

\subsubsection{Model and Parameters}
\label{subsubsec:model_and_parameters}

\begin{figure}[!htb]
  \centering
  \includegraphics[width=\columnwidth]{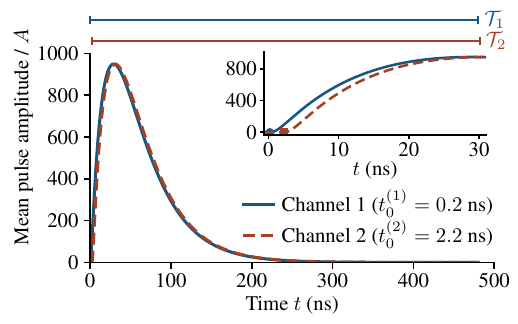}
  \caption{Mean pulses normalized by the amplitude scale \(A\) of the mean single-photon response. Bars mark observation windows and inset symbols mark photon-arrival onsets.}
  \label{fig:two_channel_mean_pulses}
\end{figure}

Two independent channels with \(N\) thresholds each use the biexponential--Gaussian model, signal parameters, threshold noise, and timing jitter of~\cite[Secs.~IV-D and V-A]{qiu2026sampling}, with threshold noise standard deviation \(s_\eta=0.05A\) and \(\Delta=20\,\mathrm{ps}\). Channel~1 has photon-arrival onset \(t_0^{(1)}=0.2\,\mathrm{ns}\), \(\mathcal T_1=[0,480]\,\mathrm{ns}\), and \(W_1=(-0.3,480.3)\,\mathrm{ns}\). Channel~2 shifts the onset and both windows by \(2\,\mathrm{ns}\) [Fig.~\ref{fig:two_channel_mean_pulses}]. The waveform onsets satisfy \(t_{\mathrm{sig}}^{(i)}=t_0^{(i)}\)~\cite[Supplemental Def.~9 and Cor.~5]{qiu2026sampling}, so \(\Delta t_{\mathrm{sig}}=t_{\mathrm{sig}}^{(1)}-t_{\mathrm{sig}}^{(2)}=-2\,\mathrm{ns}\).

\subsubsection{Numerical Methods}
\label{subsubsec:experimental_methods}

Given arrivals, each channel uses one Gaussian signal path and independent threshold noise paths. We use Gaussian basis functions and linear interpolation on a \(10\,\mathrm{ps}\) mesh augmented by arrivals~\cite[Sec.~V-B]{qiu2026sampling}. In implementing Theorem~\ref{thm:record_grid_law} and waveform Monte Carlo (MC), we skip intervals with \(Y\) above \(V_n+9s_\eta\) at both endpoints or below \(V_n-9s_\eta\) at both. For fixed \(n\), write \(\eta_n(t)=\bm b(t)^{\mathsf T}\bm G\) for interpolated basis values \(\bm b(t)\) and independent standard normal coefficients \(\bm G\). For the normalized all-ones vector \(\bm u\), \(G_\parallel=\bm u^{\mathsf T}\bm G\) is standard normal, independent of \(\bm G_\perp=\bm G-\bm u G_\parallel\). Since \(\bm b(t)^{\mathsf T}\bm u>0\),

\[
  Y(t)>\widetilde V_n(t)
  \iff G_\parallel<\frac{Y(t)-V_n-\bm b(t)^{\mathsf T}\bm G_\perp}
                  {\bm b(t)^{\mathsf T}\bm u}.
\]

For the formula, condition on \(Y,\bm G_\perp\) and apply the amplitude partition of Theorem~\ref{thm:record_grid_law} to this ratio on the mesh of Definition~\ref{def:record_grid} (\(m=30\)). With independent jitter per maximal strictly monotone segment, refine the partition to fix all timed crossings in \(\mathcal E\) on each open interval of \(G_\parallel\). Integrate the standard normal law truncated to \([-7,7]\) over these intervals.

Waveform MC adds independent jitter to each analog crossing marked \(\pm1\) before quantization. Both methods reuse timed crossings across dead times. In Section~\ref{subsec:recorded_crossing_count} we sum interval probabilities by falling-edge count and average over acquisitions. With independent samples of \(65\,536\) acquisitions per method, we combine standard errors (SEs) in quadrature for differences and use the delta method~\cite[Ch.~3]{vandervaart1998asymptotic} on paired counts for relative loss. We repeat waveform MC on the first \(16\,384\) acquisitions with \(5\,\mathrm{ps}\) interpolation spacing.

\begin{figure*}[!t]
  \centering
  \begin{overpic}[width=\textwidth]{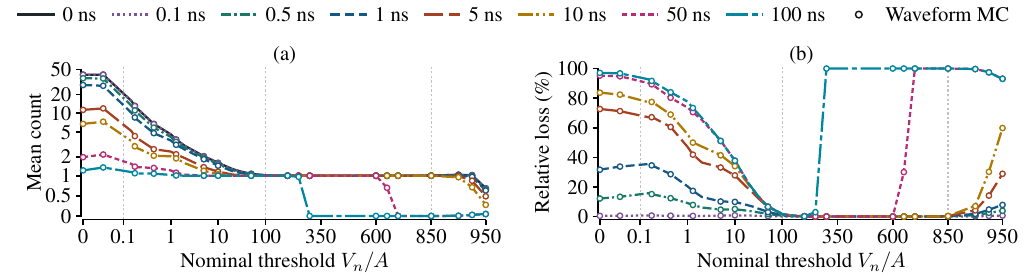}
    \renewcommand*{\theHfigurepanel}{falling-mean.\arabic{figurepanel}}%
    \setcounter{figurepanel}{0}%
    \put(28,23.5){\refstepcounter{figurepanel}\label{panel:falling_mean}}%
    \put(79,23.5){\refstepcounter{figurepanel}\label{panel:falling_loss}}%
  \end{overpic}
  \caption{Falling-edge counts. (\ref{panel:falling_mean}) Mean and (\ref{panel:falling_loss}) relative loss (\(0\,\mathrm{ns}\) omitted). Lines show formula estimates and open circles show waveform MC at selected levels. The horizontal scale is logarithmic for \(0.1\le V_n/A\le100\) and piecewise linear elsewhere. Dotted lines separate intervals. The vertical scale in (\ref{panel:falling_mean}) is linear to one and logarithmic above.}
  \label{fig:falling_mean}
\end{figure*}

\begin{figure*}[!t]
  \centering
  \begin{overpic}[width=\textwidth]{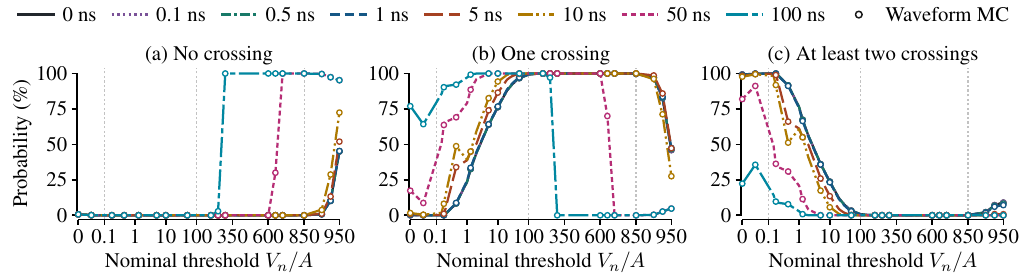}
    \renewcommand*{\theHfigurepanel}{falling-distribution.\arabic{figurepanel}}%
    \setcounter{figurepanel}{0}%
    \put(20,23.5){\refstepcounter{figurepanel}\label{panel:falling_none}}%
    \put(52,23.5){\refstepcounter{figurepanel}\label{panel:falling_one}}%
    \put(85,23.5){\refstepcounter{figurepanel}\label{panel:falling_multiple}}%
  \end{overpic}
  \caption{Probabilities of (\ref{panel:falling_none}) zero, (\ref{panel:falling_one}) one, and (\ref{panel:falling_multiple}) at least two recorded crossings on the falling edge. Lines, symbols, and horizontal scale as in Fig.~\ref{fig:falling_mean}.}
  \label{fig:falling_distribution}
\end{figure*}

For paired CRBs we sample timed crossing lists from interval probabilities independently across thresholds given \(Y\), even at equal levels. Selection yields \(\Xi^{(i)}\) and the first recorded crossing times. Write \(R_i=\{\Xi^{(i)}\ne0\}\), dropping \(i\) for one channel. For either observation with conditional score \(s\) and any fixed function \(f\) of it, Theorem~\ref{thm:record_crb}(\ref{part:record_information}) gives

\[
 \mathcal J_R-\mathcal L_R(f)=\Exp[(f-s)^2\mid R].
\]
We fit \(s\) by maximizing the empirical \(\mathcal L_R\) over linear combinations of centered functions~\cite{stein2016measurement} with a ridge penalty. The unpenalized value estimates information. Restricted fits and finite samples can reverse the information ordering.

Given arrivals, the record law is independent of intensity. Paired timing estimates use Poisson importance sampling~\cite{glynn1990likelihood,leskela2024information} with channel~1 onset shifted to \(0.19\,\mathrm{ns}\). At \(0.2\,\mathrm{ns}\) we differentiate likelihood ratios at fixed arrivals~\cite[Supplemental Sec.~II]{qiu2026difference}, stratum probabilities and weights (early counts and first arrival), and normalization given \(R_1\). We use missing-time indicators and, for first recorded times before \(25\,\mathrm{ns}\), functions of offsets from mean pulse reference times. For \(\Xi\) we add marks, counts, and later times. The independent benchmark for first recorded times~\cite[Supplemental Sec.~II]{qiu2026difference} uses the same windows, \(1\,048\,576\) proposal and \(524\,288\) nominal acquisitions, proposal onset \(0.194\,\mathrm{ns}\), and fast exponential scaled by \(0.92\). The target intensity is locally Lipschitz in onset and differentiable away from it. Both proposal intensities are bounded away from zero on local target supports in \(\mathcal T_1\). For \(k\) arrivals this bounds likelihood ratio difference quotients by \(C^{k+1}\), \(C>1\), integrable under either proposal.

At mean total detected photon count \(\Lambda=4000\), \(K=\Pi_{\bm\theta}(\mathcal T_1)\) is Poisson with \(M=\Exp K\simeq3999.975\). Since \(M\) scales with \(\Lambda\) and arrivals given \(K\) have fixed law~\cite[Prop.~3.8]{last2018lectures}, the arrival score for \(\ln\Lambda\) is \(K-M\). The derivative in \(\ln\Lambda\) of a fixed function's mean given \(R_1\) is its conditional covariance with \(K\). As a control variate we subtract the sample mean of \((K-M)^2-M\) over all acquisitions divided by the estimated recording probability. For energy estimation we screen settings using counts, marks, and offsets from mean pulse crossings (first before the peak, last at or after it). Joint fits add products and functions of counts and times, including intervals from the first crossing to the second and last. Equal levels share coefficients. In energy scans and validation the main fits encode deviations from the mark sequence \(+1,-1,+1,\ldots\).

We rank nondecreasing settings, allowing repeats, by estimated CRB from \(\Xi\). After additive screening we jointly refit all common and leading unequal settings. Searches average two objectives, fitting on each half and evaluating on the other. Dead-time and threshold-count scans and paired validation fit and evaluate on the same sample. A 16-block jackknife~\cite{miller1974jackknife} corrects information bias. Refits after each deletion give paired SEs excluding discretization and score approximation errors. Only energy validation repeats bias correction within deletions. At fixed penalty we vary functions, including dropping those constant on over \(99.9\%\) of acquisitions in Fig.~\ref{fig:energy_crb}.

\subsection{Number of Recorded Crossings}
\label{subsec:recorded_crossing_count}

In channel~1 we test 35 levels from \(0\) to \(950A\) at dead times \(0,0.1,0.5,1,5,10,50,100\,\mathrm{ns}\). Zero dead time retains all points of \(\nu_n\) with multiplicities. Relative loss is the mean decrease divided by the zero-dead-time mean at that level. After selection over \(W_1\), we count recorded crossings in both directions on the falling edge, strictly after the mean pulse peak at \(29.0653\,\mathrm{ns}\) (from \(29.08\,\mathrm{ns}\) after quantization), including empty records in averages.

The formula gives \(6.73,2.66,1.08\) crossings on average at \(0.44A\) for \(0,5,100\,\mathrm{ns}\), respectively [Fig.~\ref{fig:falling_mean}]. The probability of multiple recorded crossings drops from \(91.7\%\) to \(7.8\%\) between the extremes [Fig.~\ref{fig:falling_distribution}(\ref{panel:falling_multiple})]. Up to \(10\,\mathrm{ns}\), exactly one crossing is recorded with probability above \(99\%\) at all tested levels from \(100A\) to \(850A\). At \(50\,\mathrm{ns}\) the probability of none rises from \(30.0\%\) at \(650A\) to \(99.9\%\) at \(700A\).

Maximum absolute differences between the formula and waveform MC across 280 settings are \(0.057\) crossings for the mean and \(0.68\) and \(0.51\) percentage points for loss and category probabilities, respectively. All are within \(2.8\) SEs. Halving the waveform MC mesh spacing changes means by at most \(0.00141\) and probabilities by at most \(0.013\) percentage points.

\subsection{CRB for the Waveform Onset Difference}
\label{subsec:onset_crb}

\begin{figure*}[!t]
  \centering
  \begin{overpic}[width=\textwidth]{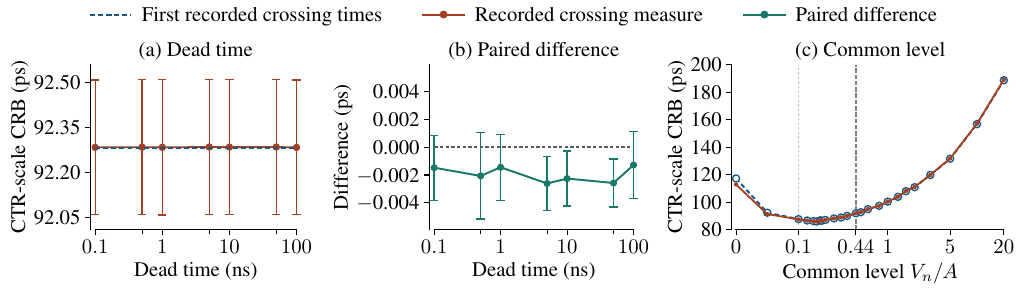}
    \renewcommand*{\theHfigurepanel}{onset-crb.\arabic{figurepanel}}%
    \setcounter{figurepanel}{0}%
    \put(19,24){\refstepcounter{figurepanel}\label{panel:onset_dead}}%
    \put(51,24){\refstepcounter{figurepanel}\label{panel:onset_difference}}%
    \put(84,24){\refstepcounter{figurepanel}\label{panel:onset_common}}%
  \end{overpic}
  \caption{CTR-scale CRB estimates for four thresholds per channel. (\ref{panel:onset_dead}) Dead-time scan at \(0.44A\) and (\ref{panel:onset_difference}) paired difference (estimate from \(\bm\tau\) minus that from \(\Xi\)) on \(65\,536\) acquisitions. Bars indicate one SE for \(\Xi\) and the difference, respectively. (\ref{panel:onset_common}) Common levels at \(5\,\mathrm{ns}\) in the independent search (\(24\,576\) acquisitions). The horizontal scale is linear up to \(V_n/A=0.1\), then logarithmic. The dashed line marks \(V_n/A=0.44\).}
  \label{fig:onset_crb}
\end{figure*}

Both channels use the same \(N=4\) thresholds. Given \(R=R_1\cap R_2\), we compare first recorded crossing times \(\bm\tau^{(i)}=(\tau_n^{(i)})_{n=1}^4\) (\(+\infty\) for misses) with recorded crossing measures \(\Xi^{(i)}\), using the same observation type in both channels. Only the onsets vary, with windows and quantization grid fixed.

For either observation let \(\mathcal J_i\) denote Fisher information about \(t_{\mathrm{sig}}^{(i)}\) given \(R_i\). The nominal shift \(100\Delta\) gives \(\mathcal J_1=\mathcal J_2\). For \(\mathcal J_i>0\), independence and~\eqref{eq:record_crb} give the variance CRB \(1/\mathcal J_1+1/\mathcal J_2\) for locally unbiased estimation of \(\Delta t_{\mathrm{sig}}\) given \(R\). Multiplying its square root by \(2\sqrt{2\ln2}\) gives the bound on the coincidence time resolution (CTR) scale~\cite[Secs.~V and VI]{qiu2026difference}.

\subsubsection{First Recorded Crossing Times versus the Recorded Crossing Measure}
\label{subsubsec:first_measure_crb}

Selection preserves the earliest timed crossing marked \(\pm1\) in \(W\) per threshold (Supplemental Corollary~\ref*{si-cor:supp_first_recorded}). Thus the CRB from \(\bm\tau\) is independent of dead time. As \(\Xi\) determines \(\bm\tau\), restricting the functions in Theorem~\ref{thm:record_crb}(\ref{part:record_information}) to \(\bm\tau\) cannot increase information given the same \(R_i\).

At all seven positive dead times with four \(0.44A\) thresholds, the CTR-scale CRB estimate from \(\bm\tau\) is \(92.28\,\mathrm{ps}\) (SE \(0.22\)) versus the independent benchmark of \(91.90\,\mathrm{ps}\) (SE \(0.14\)) [Fig.~\ref{fig:onset_crb}(\ref{panel:onset_dead})].

For the main fit, jackknife correction reverses all seven differences from positive to negative. Corrected values range from \(-0.0026\) to \(-0.0013\,\mathrm{ps}\), within \(1.5\) paired SEs of zero [Fig.~\ref{fig:onset_crb}(\ref{panel:onset_difference})]. Varying the fit gives \(-0.012\) to \(0.008\,\mathrm{ps}\).

\subsubsection{Effect of Nominal Thresholds}
\label{subsubsec:onset_threshold_levels}

At \(5\,\mathrm{ns}\) we rank \(17\,550\) settings on 24 levels from \(0\) to \(20A\), separately ranking the \(1\,365\) satisfying \(V_1\ge0.44A\). To limit false triggers, we use three times the measured baseline noise standard deviation in model units as the minimum~\cite[Sec.~VI-B]{qiu2026difference}. On \(24\,576\) acquisitions we refit all common levels and the top 32 unequal settings per search.

\begin{table}[!t]
  \caption{CTR-Scale CRB Estimates (\(\mathrm{ps}\)) at \(\tau_{\mathrm{dead}}=5\,\mathrm{ns}\)}
  \label{tab:onset_crb}
  \centering
  \footnotesize
  \setlength{\tabcolsep}{2pt}
  \renewcommand{\arraystretch}{1.12}
  \begin{tabular*}{\columnwidth}{@{\extracolsep{\fill}}lrrr@{}}
  \hline
  \((V_1,V_2,V_3,V_4)/A\) & \multicolumn{1}{c}{\(\bm\tau\)} & \multicolumn{1}{c}{\(\Xi\)} & Difference (SE)\\
  \hline
  \((0.44,0.44,0.44,0.44)\) & 92.28 & 92.28 & \(-0.003\) (0.002)\\
  \((0.44,0.44,0.44,0.5)\) & 92.32 & 92.32 & \(-0.003\) (0.002)\\
  \hline
  \((0.16,0.16,0.16,0.16)\) & 86.69 & 86.67 & \(0.021\) (0.013)\\
  \((0.1,0.1475,0.1475,0.8)\) & 85.99 & 85.89 & \(0.093\) (0.022)\\
  \hline
  \end{tabular*}
  \par\smallskip
  \parbox{\columnwidth}{\footnotesize Validation reuses the \(65\,536\) scan acquisitions, independent of the search. Each difference is the unrounded estimate from \(\bm\tau\) minus that from \(\Xi\), with a paired SE.}
\end{table}

With \(V_1\ge0.44A\), four \(0.44A\) thresholds rank first (Table~\ref{tab:onset_crb}). The selected unequal setting raises the estimate for \(\Xi\) by \(0.04\,\mathrm{ps}\) (SE \(0.13\)). On the full grid the selected common level is \(0.16A\) [Fig.~\ref{fig:onset_crb}(\ref{panel:onset_common})]. From the first to the last row the estimate for \(\Xi\) drops by \(6.39\,\mathrm{ps}\) (SE \(0.24\)). In the last row it is \(0.093\,\mathrm{ps}\) (SE \(0.022\)), or \(0.11\%\), below that from \(\bm\tau\). Refining interpolation from 10 to \(5\,\mathrm{ps}\) on the same acquisitions changes the ten distinct paired differences in Fig.~\ref{fig:onset_crb}(\ref{panel:onset_difference}) and Table~\ref{tab:onset_crb} by less than \(0.00055\,\mathrm{ps}\).

\subsection{CRB for the Mean Signal Energy}
\label{subsec:energy_crb}

\begin{figure*}[!t]
  \centering
  \begin{overpic}[width=\textwidth]{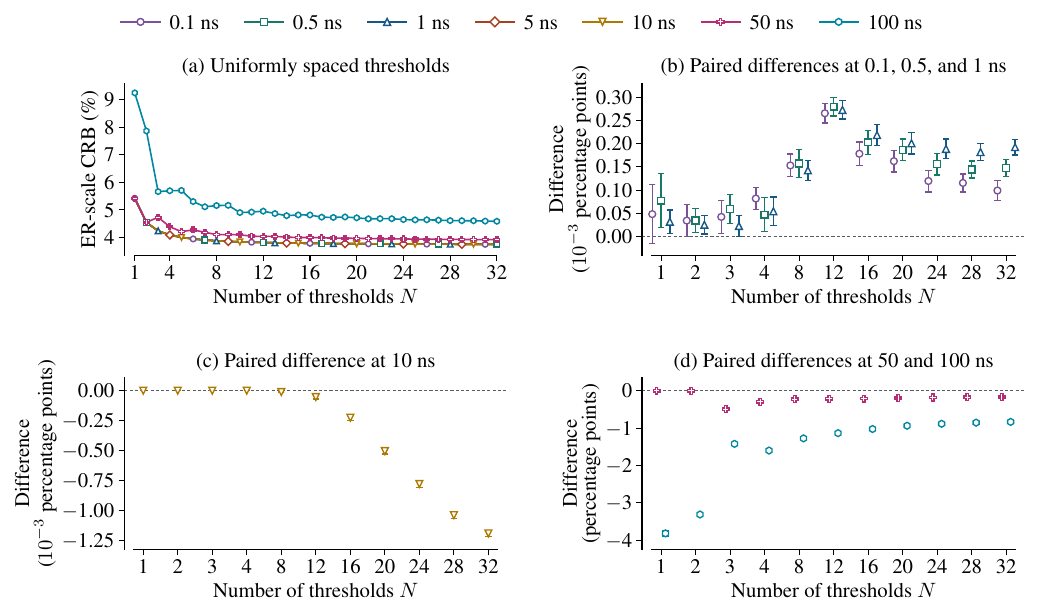}
    \renewcommand*{\theHfigurepanel}{energy-crb.\arabic{figurepanel}}%
    \setcounter{figurepanel}{0}%
    \put(27,52){\refstepcounter{figurepanel}\label{panel:energy_uniform}}%
    \put(79,52){\refstepcounter{figurepanel}\label{panel:energy_difference}}%
    \put(27,24){\refstepcounter{figurepanel}\label{panel:energy_ten}}%
    \put(79,24){\refstepcounter{figurepanel}\label{panel:energy_long}}%
  \end{overpic}
  \caption{ER-scale CRB estimates for uniformly spaced thresholds. (\ref{panel:energy_uniform}) Markers alternate among the five curves up to \(10\,\mathrm{ns}\). (\ref{panel:energy_difference})--(\ref{panel:energy_long}) Paired differences (estimate at \(5\,\mathrm{ns}\) minus that at the indicated dead time) with one paired SE for selected values of \(N\) shown at equal spacing. Units are \(10^{-3}\) percentage points in (\ref{panel:energy_difference}), (\ref{panel:energy_ten}) and percentage points in (\ref{panel:energy_long}).}
  \label{fig:energy_crb}
\end{figure*}

We evaluate the CRB for mean signal energy \(\mu\) in~\eqref{eq:mean_signal_energy} from \(\Xi^{(1)}\) given \(R_1\). Only \(\Lambda\) varies, so \(\mathrm d\mu/\mathrm d\ln\Lambda=\mu\). For information \(\mathcal J_{R_1}>0\) about \(\ln\Lambda\), \eqref{eq:record_crb} gives the variance bound \(\mu^2/\mathcal J_{R_1}\). Expressing its square root as a Gaussian full width at half maximum relative to \(\mu\)~\cite[Eq.~(5.38)]{iaea2014nuclear} gives the bound on the energy resolution (ER) scale
\[
  100\,\frac{2\sqrt{2\ln 2}}{\sqrt{\mathcal J_{R_1}}}\,\%.
\]

\subsubsection{Number of Thresholds and Dead Time}
\label{subsubsec:energy_uniform}

For \(n=1,\ldots,N\), fix \(V_n=nV_{\mathrm p}/(N+1)\) using the nominal peak \(V_{\mathrm p}=\max_{t\in\mathcal T_1}\Exp[Y_{\bm\theta}(t)]\simeq949.37A\). Reusing records at shared levels for each dead time, we estimate the ER-scale CRB \(\mathrm{ER}_N\) on the same \(262\,144\) acquisitions for \(1\le N\le32\) and all seven positive dead times.

At dead times up to \(10\,\mathrm{ns}\), estimates decrease with \(N\), from \(5.422\%\) to \(3.754\%\) at \(5\,\mathrm{ns}\) [Fig.~\ref{fig:energy_crb}(\ref{panel:energy_uniform})]. Direct unconditional observation of \(K\) gives information \(M\) and \(\mathrm{ER}_K=100\sqrt{8\ln2/M}\,\%\).

For the five positive dead times through \(10\,\mathrm{ns}\), log--log regression of the estimated excess variance ratio \((\mathrm{ER}_N/\mathrm{ER}_K)^2-1=M/\mathcal J_{R_1}-1\) on \(N\) over \(2\le N\le16\) gives decay exponents of \(1.2473\)--\(1.2499\) for the main score fit and \(1.1755\)--\(1.1911\) using only counts, marks, and offsets. For the main fit we propose the empirical approximation
\begin{equation}
  \mathrm{ER}_N\approx
  \mathrm{ER}_K\sqrt{1+\frac{0.1574}{N}
  \left(2+3\sqrt{\frac{6}{N+1}}\right)}.
  \label{eq:energy_count_fit}
\end{equation}
Unweighted least squares on 75 estimates for \(2\le N\le16\) gives \(0.1574\). For continuous \(N>0\), put \(z=\sqrt{6/(N+1)}\). The negative log--log slope of the fitted excess variance ratio is
\[
 -\frac{\mathrm d\ln[(2+3z)/N]}{\mathrm d\ln N}
 =\frac54-\frac{(z-1)^2(z+2)}{4(2+3z)}.
\]
The maximum is \(5/4\) at \(N=5\) with a quadratic decrease nearby. Across all 155 estimates for \(2\le N\le32\), the root-mean-square and maximum absolute residuals of~\eqref{eq:energy_count_fit} are \(0.00069\) and \(0.00207\) percentage points, respectively.

In the continuous model~\cite[Def.~8]{qiu2026sampling}, the unconditional information loss equals the minimum mean squared error in predicting \(K\) from \(\Xi\). Nearby thresholds recover the conditional distributions identifying \(K\), and empty records become exponentially rare. Supplemental Theorem~\ref*{si-thm:supp_energy_limit} gives an asymptotically exact representation and \(\mathrm{ER}_N\to\mathrm{ER}_K\simeq3.72331\%\), uniformly in \(\tau_{\mathrm{dead}}>0\). The gap decays more slowly than any inverse power of \(N\), limiting~\eqref{eq:energy_count_fit} to a finite range.

Relative to \(5\,\mathrm{ns}\), shorter dead times lower the main estimates by \(0.000023\)--\(0.000280\) percentage points. At \(10\,\mathrm{ns}\) the largest increase is \(0.0012\) percentage points. Dropping rarely varying functions preserves all 96 reductions. Using only counts, marks, and offsets reverses 62 signs and 20 of 32 at \(10\,\mathrm{ns}\). No signs reverse at \(50\) or \(100\,\mathrm{ns}\), where \(N=4\) estimates rise from \(4.093\%\) to \(4.390\%\) and \(5.695\%\) [Fig.~\ref{fig:energy_crb}(\ref{panel:energy_difference})--(\ref{panel:energy_long})].

At \(50\,\mathrm{ns}\), raising \(N\) from 2 to 3 increases the estimate by \(0.179\) percentage points (paired SE \(0.004\)). As the highest threshold rises from \(2V_{\mathrm p}/3\) to \(3V_{\mathrm p}/4\), the fraction of acquisitions with a falling-edge crossing recorded there drops from \(96.2\%\) to \(0.0053\%\), consistent with the rise in the zero-count probability in Fig.~\ref{fig:falling_distribution}(\ref{panel:falling_none}).

For \(N=1,3,7,15,31\), each record determines the preceding one. Given recording at \(V_{\mathrm p}/2\), the CRB cannot increase if the recording probability and conditional information in the smaller record are positive [Theorem~\ref{thm:record_crb}(\ref{part:record_information})]. All acquisitions recorded this level. Estimates decrease at all seven dead times.

\subsubsection{Effect of Nominal Thresholds}
\label{subsubsec:energy_threshold_levels}

For four thresholds at \(5\,\mathrm{ns}\) we rank \(27\,405\) settings on 27 levels spanning \(0.005V_{\mathrm p}\) to \(0.99V_{\mathrm p}\), then \(2\,350\) near the leading common and six leading unequal settings. Each stage uses \(16\,384\) fresh acquisitions, jointly refitting all common and the top 64 unequal settings.

The highest-ranked setting in the refined search is \((0.18,0.425,0.725,0.955)V_{\mathrm p}\). On \(65\,536\) validation acquisitions independent of the search and scan in Fig.~\ref{fig:energy_crb}, the ER-scale CRB estimates are \(4.094\%\) for uniform spacing and \(3.926\%\) for the selected setting, a reduction of \(0.168\) percentage points (paired SE \(0.003\)), or \(4.10\%\). On the first \(8\,192\), halving the interpolation spacing at \(m=30\) changes each by less than \(0.00001\) percentage points.

\subsubsection{Effect of Direction Marks}
\label{subsubsec:energy_marks}

Dropping marks after selection preserves times, threshold indices, and \(R_1\), so information cannot increase [Theorem~\ref{thm:record_crb}(\ref{part:record_information})]. At \(N=4\) and \(5\,\mathrm{ns}\), deviations from \(+1,-1,+1,\ldots\) occur in one validation acquisition for uniform spacing and 390 for the selected setting. Both main estimates change by less than \(0.00001\) percentage points, within one paired SE of zero. For the selected setting, using only counts, marks, and offsets gives an increase of \(0.00045\) percentage points (SE \(0.00010\)) upon removing marks.

\section{Conclusion}
\label{sec:conclusion}

We derived the record law, a finite-dimensional approximation converging in total variation, and conditional Cram\'er--Rao bounds. With four \(0.44A\) thresholds per channel, the main fit detected no reduction in the CTR-scale CRB from adding later crossings and marks to first recorded crossing times at the seven positive dead times tested. At \(5\,\mathrm{ns}\) the selected four thresholds lowered the estimated ER-scale CRB by \(4.10\%\) relative to uniform spacing.

For uniform spacing and the five positive dead times through \(10\,\mathrm{ns}\), the main fit suggests \(N^{-5/4}\) decay of the excess variance ratio over \(2\le N\le16\). Under the conditions of Supplemental Theorem~\ref*{si-thm:supp_energy_limit}, the ER-scale CRB given recording approaches the unconditional photon count bound uniformly over positive dead times but more slowly than any inverse power of \(N\).

\section*{Acknowledgment}

The authors used OpenAI GPT to help develop the probabilistic framework and derive the results in Sections~\ref{sec:recorded_crossing_distribution} and~\ref{sec:precision_bounds} and the Supplemental Material. They also used it to design simulations, write code, prepare figures, and interpret results in Section~\ref{sec:numerical_experiment}, and to draft and edit the text throughout.

\makeatletter
\begingroup
\edef\@currentlabel{\arabic{equation}}\label{mt-main-equation-count}
\edef\@currentlabel{\arabic{definition}}\label{mt-main-definition-count}
\edef\@currentlabel{\arabic{proposition}}\label{mt-main-proposition-count}
\edef\@currentlabel{\arabic{theorem}}\label{mt-main-theorem-count}
\edef\@currentlabel{\arabic{corollary}}\label{mt-main-corollary-count}
\edef\@currentlabel{\arabic{lemma}}\label{mt-main-lemma-count}
\edef\@currentlabel{\arabic{figure}}\label{mt-main-figure-count}
\edef\@currentlabel{\arabic{table}}\label{mt-main-table-count}
\endgroup
\makeatother

\nocite{faure2015van,louis1982finding,beliaev2023smooth,gasull2020chebyshev,mathis2024expectation}
\bibliographystyle{IEEEtran}
\bibliography{references}

\end{document}


\setlength{\abovedisplayskip}{5.25pt}
\setlength{\belowdisplayskip}{\abovedisplayskip}
\setlength{\abovedisplayshortskip}{\abovedisplayskip}
\setlength{\belowdisplayshortskip}{\abovedisplayskip}
\raggedbottom
\clubpenalty=10000
\widowpenalty=10000
\displaywidowpenalty=10000
\interdisplaylinepenalty=10000
\AddToHook{env/definition/before}{\Needspace{4\baselineskip}}
\AddToHook{env/proof/before}{\Needspace{3\baselineskip}}
\newenvironment{titledproof}[1]{\begin{proof}[\nopunct]\textit{#1.}\enspace\ignorespaces}{\end{proof}}
\newcommand{\SIpropositionlines}{11}
\AddToHook{env/proposition/before}{\Needspace{\SIpropositionlines\baselineskip}}
\setlength{\emergencystretch}{5em}

\title{Supplemental Material for\\ Multi-Threshold Sampling: Distribution of the Recorded Crossing Measure and Precision Bounds for Parameter Estimation}
\author{Ao Qiu and Qingguo Xie}
\maketitle

\setcounter{equation}{\getrefnumber{mt-main-equation-count}}
\setcounter{definition}{\getrefnumber{mt-main-definition-count}}
\setcounter{proposition}{\getrefnumber{mt-main-proposition-count}}
\setcounter{theorem}{\getrefnumber{mt-main-theorem-count}}
\setcounter{corollary}{\getrefnumber{mt-main-corollary-count}}
\setcounter{lemma}{\getrefnumber{mt-main-lemma-count}}
\setcounter{figure}{\getrefnumber{mt-main-figure-count}}
\setcounter{table}{\getrefnumber{mt-main-table-count}}

We use the notation and references of the main article and continue its equation and result numbering.

\section{First Recorded Crossing Times under Independent Timing Jitter}
\label{sec:supp_first_recorded}

Following~\cite[Def.~6]{qiu2026sampling}, let \(\tau_n\) be the first recorded crossing time at threshold \(n\), or \(+\infty\) if none is recorded. For \(t\in\R\), use the amplitude sets in~\mainequationref{eq:record_timed_levels} to define
\[
  \mathcal V_{n,t}
    =\bigcup_{\substack{e=(g,\sigma)\in\mathcal E\\g\le t}}\mathcal U_{n,e}.
\]

\begin{corollary}[Joint CDF of first recorded crossing times]
\label{cor:supp_first_recorded}
Under the assumptions of Theorem~\ref*{thm:record_law}, for every nonempty \(\mathcal I\subseteq[N]\) and \(\bm t=(t_n)_{n\in\mathcal I}\in\R^{\mathcal I}\),
\begin{equation}
  \begin{aligned}
    F_{\mathcal I}(\bm t)
    &=\Prob\{\tau_n\le t_n\text{ for all }n\in\mathcal I\}\\
    &=\Exp\left[\prod_{n\in\mathcal I}
      \kappa\bigl(D_n,\mathcal V_{n,t_n}-V_n\bigr)\right].
  \end{aligned}
  \label{eq:supp_first_recorded_cdf}
\end{equation}
\end{corollary}

\begin{proof}
The jitter assignment in the proof of Theorem~\ref*{thm:record_law} preserves the record law given \(Y,\bm\eta\). At each threshold, selection retains the earliest timed crossing in \(W\) with mark \(\pm1\). Under this assignment, \(\tau_n\le t_n\) is equivalent almost surely to \(\widetilde V_n(T_-)\in\mathcal V_{n,t_n}\). Conditioning as before gives~\eqref{eq:supp_first_recorded_cdf}.
\end{proof}

\section{Energy Resolution with Uniformly Spaced Thresholds}
\label{sec:supp_energy}

Use the continuous biexponential--Gaussian model of~\cite[Def.~8]{qiu2026sampling} in one channel with untruncated Gaussian laws and \(T_-<t_0<T_+\). Assume the quantization grid \(W\cap\Delta\mathbb Z\) has at least 369 points. Its first 369 points \(g_1<\cdots<g_{369}\) must satisfy \(g_2+\Delta/2<T_-\). In channel~1 (main article, Section~\ref*{subsubsec:model_and_parameters}), \(W_1\) contains \(24\,029\) grid points and \(g_2+\Delta/2=-0.25\,\mathrm{ns}<T_-\). For \(V_-<V_+\) in \(\R\), set
\[
 V(x)=V_-+(V_+-V_-)x,\qquad V_n=V(n/(N+1)).
\]
The main article (Section~\ref*{subsubsec:energy_uniform}) uses \(V_-=0\), \(V_+=V_{\mathrm p}\). Only \(\ln\Lambda\) varies. The photon count \(K=\Pi_{\bm\theta}(\mathcal T)\) has mean \(M=\Exp K\). On this uniform threshold grid, let \(\mathcal J\) and \(\mathcal J_R\) denote Fisher information about \(\ln\Lambda\) from \(\Xi\) unconditionally and given \(R=\{\Xi\ne0\}\), respectively. We suppress their dependence on \(N\) and the dead time. For \(\mu\) in~\mainequationref{eq:mean_signal_energy}, let \(\mathrm{ER}_N\) be the ER-scale CRB given \(R\) and \(\mathrm{ER}_K\) the unconditional bound from \(K\).

\subsection{Asymptotically Exact Representation and Limit}
\label{subsec:supp_energy_count}

Successive uniform threshold grids are not nested. To express information as a sum of nonnegative increments, use the nested sequence \(V'_j=V(x_j)\), \(j\ge1\)~\cite{faure2015van}, on one signal path with independent threshold noise paths and jitter draws. Set
\[
 j=\sum_{k\ge0}b_k2^k,\qquad x_j=\sum_{k\ge0}b_k2^{-k-1},\qquad b_k\in\{0,1\}.
\]
For \(N=2^m-1\) the first \(N\) thresholds form the uniform threshold grid. Let \(\mathcal F_j\) be generated by the records at \(V'_1,\ldots,V'_j\), with \(\mathcal F_0\) trivial. Put \(\widehat K_j=\Exp[K\mid\mathcal F_j]\). The unconditional information for this sequence is
\begin{equation}
 \mathcal J_N^{\mathrm{nest}}\triangleq\sum_{j=1}^N
 \Exp[(\widehat K_j-\widehat K_{j-1})^2].
 \label{eq:supp_energy_nested}
\end{equation}
At each fixed dead time, \(\mathcal J_N^{\mathrm{nest}}\) is nondecreasing in \(N\).

\newcounter{thmpart}[theorem]
\renewcommand{\thethmpart}{\roman{thmpart}}
\begin{theorem}[Energy resolution with uniformly spaced thresholds]
\label{thm:supp_energy_limit}
Fix the model parameters, windows, \(\Delta\), \(V_-\), and \(V_+\). All conclusions hold uniformly in \(\tau_{\mathrm{dead}}>0\) as \(N\to\infty\).

\refstepcounter{thmpart}\label{part:supp_energy_rep}%
\textup{(\thethmpart) Representation.}
\begin{equation}
 \mathrm{ER}_N=100\sqrt{\frac{8\ln2}{\mathcal J_N^{\mathrm{nest}}}}\,\%
 +o(\mathrm{ER}_N-\mathrm{ER}_K).
 \label{eq:supp_energy_rep}
\end{equation}

\refstepcounter{thmpart}\label{part:supp_energy_limit}%
\textup{(\thethmpart) Limit and rate.} We have \(\mathcal J_N^{\mathrm{nest}}\uparrow M\) and
\begin{equation}
\begin{gathered}
 \mathcal J_R\to M,\qquad
 \mathrm{CRB}_R(\mu)\to\mu^2/M,\\
 \mathrm{ER}_N\to\mathrm{ER}_K=100\sqrt{8\ln2/M}\,\%.
\end{gathered}
\label{eq:supp_energy_limit}
\end{equation}
For every \(a>0\), \(N^a(\mathrm{ER}_N-\mathrm{ER}_K)\to\infty\).
\end{theorem}

\Needspace{8\baselineskip}
\subsection{Proof of the Representation and Limit}
\label{subsec:supp_energy_limit}

We derive~\eqref{eq:supp_energy_limit} from Lemma~\ref{lem:supp_count}, prove the lemma by identifying the signal path and then establish the rate and representation.

\subsubsection{Information and conditioning}
The mean signal energy \(\mu\) and the mean count \(M=\int_{\mathcal T}\lambda_{\bm\theta}(t)\,\mathrm dt\) both scale with \(\Lambda\). Given \(K\), arrivals in \(\mathcal T\) have a fixed law~\cite[Prop.~3.8]{last2018lectures}, as does \(\Xi\) by causality and \(t_0>T_-\). For \(M\le M_+\), the summable bound \((k+M_+)M_+^k/k!\) on the Poisson mixture derivatives permits termwise differentiation. The unconditional score is \(\Exp[K\mid\Xi]-M\)~\cite[Sec.~3]{louis1982finding}. By Theorem~\ref*{thm:record_crb}(\ref*{part:record_information}) and total variance, \(\mathcal J\) satisfies
\begin{equation}
 M-\mathcal J=\min_b\Exp[(K-b(\Xi))^2].
 \label{eq:supp_energy_loss}
\end{equation}
For the nested sequence, \(\widehat K_j-M\) is a martingale with orthogonal increments, so \(\mathcal J_N^{\mathrm{nest}}=\operatorname{Var}(\widehat K_N)\le M\).

At two fixed times in \((T_-,t_0)\), \(Y=0\). Require opposite nonzero comparison states there and the first intervening crossing to be timed in \(W\). Nonsingular Gaussian threshold noise, independent Gaussian jitter and compactness give probability at least \(c>0\) throughout \([V_-,V_+]\). These events are independent across thresholds and each implies \(R\). All crossings can miss \(W\), so \(0<1-r\le(1-c)^N\) for \(r=\Prob(R)\).

Since the empty record is unique, \mainequationref{eq:record_information} gives
\[
 \mathcal J=r\mathcal J_R
 +\frac{(\Exp[(K-M)\ind_{R^c}])^2}{r(1-r)}.
\]
H\"older's inequality gives \(|\Exp[(K-M)\ind_{R^c}]|\le\|K-M\|_4(1-r)^{3/4}\). Since \(r\mathcal J_R\le M\) and \(K\) is Poisson,
\begin{equation}
 |\mathcal J_R-\mathcal J|=O(\sqrt{1-r}).
 \label{eq:supp_trigger_error}
\end{equation}

\subsubsection{Identification from first recorded crossing times}
Selection preserves the earliest timed crossing in \(W\) with mark \(\pm1\) at each threshold. For \(J\sim P_J\) and \(a_\Delta=g_1-\Delta/2\), extend the inclusion probability in~\cite[Sec.~IV-B]{qiu2026sampling} continuously to \(t\in\mathcal T\) by
\[
 w_{g_j}(t)=\Prob\{a_\Delta\le t+J<g_j+\Delta/2\}.
\]
For continuous \(x\) with finitely many zeros, all simple and off the dyadic time grids of \(\mathcal T\), put
\[
 B_j(x)=1-\prod_{t\in(T_-,T_+):\,x(t)=0}(1-w_{g_j}(t)).
\]
The limit superior over dyadic refinements using midpoints of sign-changing cells extends \(B_j\) to a Borel function. At nominal threshold \(V_n=s_\eta v\), a jointly measurable version of the conditional CDF of \(\tau_n\) given \(Y=s_\eta f\) is
\begin{equation}
 F(g_j\mid v,f)=\Exp_Z B_j(f+Z-v),\quad Z=-\eta_n/s_\eta.
 \label{eq:supp_energy_kernel}
\end{equation}
For fixed \(v\) the root conditions hold almost surely as shown below. The product follows from Corollary~\ref{cor:supp_first_recorded} and independent jitter.

\Needspace{6\baselineskip}
\begin{lemma}[Identification of the photon count]
\label{lem:supp_count}
Almost surely, \(v\mapsto F(g_j\mid v,Y/s_\eta)\) is continuous for each \(j\). The count \(K\) has a measurable version with respect to the \(\sigma\)-algebra generated by these values for \(1\le j\le369\) and \(s_\eta v=V(x)\), \(x\in\mathbb Q\cap(0,1)\).
\end{lemma}

\begin{titledproof}{Proof of the limits in Theorem~\ref{thm:supp_energy_limit}(\ref{part:supp_energy_limit})}
For \((j,v)\) in Lemma~\ref{lem:supp_count}, average \(\ind\{\tau_n\le g_j\}\) over \(|V_n-s_\eta v|\le(V_+-V_-)/\sqrt N\). There are \(\sim2\sqrt N\) terms, independent given \(Y\) by the assumptions of Theorem~\ref*{thm:record_law}. The conditional variance of the average is \(O(N^{-1/2})\) and its conditional mean tends to \(F(g_j\mid v,Y/s_\eta)\) by continuity. Boundedness gives \(L^2\) convergence also for polynomials in finitely many averages.

These finite-coordinate polynomials are dense in \(L^2\) of the stated \(\sigma\)-algebra by density of continuous functions and the Stone--Weierstrass theorem on the compact product of unit intervals. Approximate \(K\) arbitrarily closely, then substitute the averages. Since \(\Xi\) determines all first recorded crossing times, \eqref{eq:supp_energy_loss} gives
\[
 \sup_{\tau_{\mathrm{dead}}>0}(M-\mathcal J)
 \le\min_b\Exp[(K-b(\tau_1,\ldots,\tau_N))^2]\to0 .
\]
At \(N=2^m-1\), \(\mathcal J_N^{\mathrm{nest}}=\mathcal J\) by relabeling. The limits follow by monotonicity, \eqref{eq:supp_trigger_error} and~\mainequationref{eq:record_crb} with \(\mathrm d\mu/\mathrm d\ln\Lambda=\mu\). Convergence is uniform because selection depends only on \(\lceil\tau_{\mathrm{dead}}/\Delta\rceil\) capped at the number of grid points in \(W\), independent of \(N\).
\end{titledproof}

\subsubsection{Signal paths and dependence on the threshold level}\label{subsubsec:supp_energy_paths}
To prove Lemma~\ref{lem:supp_count}, set \(\chi_0(t)=e^{-t^2/(2\ell_\eta^2)}\). The covariance expansion~\cite[Eq.~(2.2)]{beliaev2023smooth} represents the exact noise process \(Z\) as
\[
 Z(t)=\chi_0(t)\sum_{k\ge0}G_k\frac{(t/\ell_\eta)^k}{\sqrt{k!}},
 \quad G_k\overset{\mathrm{iid}}{\sim}\mathcal N(0,1).
\]
On each complex disk, \(\sum c_k|G_k|\) with summable \(c_k\ge0\) bounds the absolute series for any fixed derivative order, including zero. This gives analytic paths and Gaussian tails by weighted Cauchy--Schwarz and exponential moments of \(G_k^2\).

Use independent copies at scale \(\ell_h\) for \(H_i=h(1+s_h Z_i^h)\). Almost surely \(f=Y/s_\eta\) vanishes up to the first arrival (throughout if \(K=0\)) and is continuous with analytic pieces extending past their endpoints. Each arrival gives a nonzero derivative jump \(h'(0+)(1+s_hZ_i^h(0))/s_\eta\), so \(K\) counts exactly these jumps. On each analytic piece after the first arrival, one-sided endpoint derivatives are nonzero and interior stationary points are nondegenerate. Nonzero heights at arrivals, stationary points and \(T_+\) are pairwise distinct.

Condition on distinct arrival times. After the first arrival, its response alone gives nonsingular Gaussian laws for values and first derivatives at distinct times by Hermite interpolation and the nonzero multiplier. The same holds for the first two derivatives at one point. Use one-sided derivatives at arrivals. On compact subsets of piece interiors,
\[
 (f'(s),f''(s)),\qquad(f'(s),f'(t),f(s)-f(t))
\]
have bounded densities, in the second case away from \(s=t\). With bounded derivatives, a zero forces a mesh value within \(O(\varepsilon)\) of zero at spacing \(\varepsilon\). Union bounds give \(O(\varepsilon^{-1}\varepsilon^2)\) and \(O(\varepsilon^{-2}\varepsilon^3)\), respectively. For a fixed endpoint \(t\), use \((f'(s),f(s)-f(t))\) on a one-dimensional mesh. Gaussian densities handle fixed times. Remove the bounds and exhaust by compact subintervals. Rational subdivisions relative to piece endpoints, countable derivative bounds and minima give a Borel set of inputs.

\begin{lemma}[Dependence on the signal and threshold]
\label{lem:supp_voltage}
For continuous \(f\) analytic on finitely many closed pieces, \(F(g_j\mid\cdot,f)\) extends to an entire function. For two such inputs \(z=f-v\) and \(\tilde z\) with a common partition into \(p\) pieces, the single-threshold records can be coupled to differ with probability at most
\[
 C(1+p+B)\|z-\tilde z\|_\infty,
\]
where \(B\) bounds both piecewise \(C^2\) norms and \(C\) is independent of \(p,B,\tau_{\mathrm{dead}}\).
\end{lemma}

\begin{proof}
Write \(P=(z+Z)/\chi_0=G_0+G_1t/\ell_\eta+L(t)\) with \(L\) independent of \(G_0,G_1\). Given \(L\), integrating over \(G_1=-\ell_\eta L'(t)\) on monotone pieces bounds the expected stationary point count by \(\ell_\eta\int|L''|/\sqrt{2\pi}\), of expectation \(O(1+B)\). Constant pieces are hit with probability zero. Integrating over \(G_0\) excludes roots at stationary points, endpoints and fixed mesh points.

Define \(\tilde P\) with the same \(Z\) and assume \(e=\|P-\tilde P\|_\infty>0\). By the bounded density of \(G_0\), except with probability \(O((1+p+B)e)\), both paths avoid \([-2e,2e]\) at stationary points and partition points. On each component of \(\{|P|\le e\}\), \(P\) runs monotonically between \(\pm e\). Thus \(\tilde P\) has a root there and, since \(|\tilde P|\le2e\), no stationary point. This pairs all roots with matching directions. Total displacement is bounded by the band length, of mean \(\int_{\mathcal T}\Prob(|P(t)|\le e)\,\mathrm dt=O(e)\). Given the paths, use one independent jitter draw per pair. Bounded jitter density and the finite grid bound the probability of a change in \(W\) by a constant times total displacement. Selection preserves agreement. Average the resulting bounds on record probability differences and match common mass, using \(\min\chi_0>0\). For \(Y/s_\eta\) the maximum \(C^2\) norm over \(K+1\) pieces is integrable by the series bounds and Poisson count.

To obtain the entire extension in \(v\), approximate 1 by
\(\chi_m(t)=\chi_0(t)\sum_{k=0}^m(t^2/(2\ell_\eta^2))^k/k!\).
Its finite coefficient vector \(\bm a_m\) has even entries \(\sqrt{(2k)!}/(2^k k!)\) and odd entries zero, so \(\|\bm a_m\|^2\le m+1\). We have \(\chi_m\to1\) in \(C^2\) and \(\|1-\chi_m\|_\infty=O(C_0^{m+1}/(m+1)!)\) for \(C_0=\max_{t\in\mathcal T}t^2/(2\ell_\eta^2)\). With the first \(2m+1\) series coefficients \(\bm G=(G_0,\ldots,G_{2m})\), boundedness of \(B_j\) gives entire functions
\[
 F_{j,m}(\zeta)=\Exp\left[B_j(f+Z)
 e^{-\zeta\langle\bm a_m,\bm G\rangle-\zeta^2\|\bm a_m\|^2/2}\right].
\]
Translating the first \(2m+1\) Gaussian coordinates gives \(F_{j,m}(\zeta)=\Exp B_j(f+Z-\zeta\chi_m)\) for real \(\zeta\). The Lipschitz bound gives
\[
 \sup_{x\in[-\rho,\rho]}|F_{j,m}(x)-F(g_j\mid x,f)|
 =O_{\rho}\left(\frac{C_0^{m+1}}{(m+1)!}\right).
\]

For \(\zeta=x+\mathrm i y\), \(|F_{j,m}(\zeta)|\le e^{(m+1)y^2/2}\). Thus the subharmonic function \(\ln|F_{j,m+1}-F_{j,m}|\) is at most \(C_{\rho}m\) on \(|x|\le \rho,\ 0\le y\le \rho\), and at most \(C_{\rho}m-m\ln m\) on the base by the factorial bound. The maximum principle gives
\[
\begin{aligned}
 \ln|F_{j,m+1}-F_{j,m}|&\le C_{\rho}m-m\ln(m)\,b(x,y),\\
 b(x,y)&=\cos\frac{\pi x}{2\rho}
 \frac{\sinh(\pi(\rho-y)/(2\rho))}{\sinh(\pi/2)} .
\end{aligned}
\]
Indeed \(b\) is harmonic, zero on the other sides, in \([0,1]\) on the base and at least \(c_\rho>0\) on the half-sized rectangle. There the differences are bounded by the summable \(\exp(C_\rho m-c_\rho m\ln m)\). Reflection gives locally uniform convergence on \(\mathbb C\).
\end{proof}

\subsubsection{Separation by the quantization grid}
For \(1\le j\le369\) put \(L_j=w_{g_j}-w_{g_j}^2/2\). For \(b>a_\Delta\) write \(w_b^*(t)=\Prob\{a_\Delta\le t+J<b\}\), so \(w^*_{g_j+\Delta/2}=w_{g_j}\).

\begin{lemma}[Separation of crossing times]
\label{lem:supp_separation}
For each \(t\in\mathcal T\), the vectors \((L_j(t))_j\) and \((L_j'(t))_j\) are linearly independent. For \(s\ne t\) in this interval and polynomials \(P,Q\) of degree at most four vanishing at zero,
\[
 P(w_{g_j}(s))+Q(w_{g_j}(t))=0\quad\text{for all }j
\]
implies \(P=Q=0\).
\end{lemma}

\begin{proof}
For the first two cutoffs \(b=g_j+\Delta/2<T_-\), let \(w=w_b^*(t)\). In
\[
 \frac{L_j'(t)}{L_j(t)}
 =\frac{1-w}{1-w/2}\,
 \frac{\Exp[J\mid a_\Delta\le t+J<b]}{s_J^2}
\]
the positive factor strictly decreases with \(b\) and the negative factor strictly increases. This proves the first assertion.

Order the functions of \(b\) as the constant 1 followed by the first four powers of \(w_b^*(s)\), then those of \(w_b^*(t)\). To see linear independence, expand about their limits as \(b\to\infty\). For \(y\in\{s,t\}\), powers of \(1-\Phi((b-y)/s_J)\sim s_J\varphi((b-y)/s_J)/(b-y)\) have distinct quadratic rates for unequal powers and distinct linear rates for equal powers. Here \(\Phi,\varphi\) are the standard normal CDF and density.

Reducing Taylor series to distinct leading orders gives a nonzero Vandermonde factor in each prefix Wronskian. For powers through \(p,q\) at \(s,t\), respectively, triangular column operations replace \(w_x^*(y)^k\) by \((w_x^*(y)-w_b^*(y))^k\). Differentiate in \(x\) at \(b\). Row \(r\) gives zero for \(r<k\), otherwise \((\partial_b w_b^*(y))^k\) times a polynomial in \(b\) of degree at most \(r-k\) by Gaussian differentiation. Removing the positive factors leaves degree at most \(\sum_{r=1}^{p+q}r-\sum_{r=1}^p r-\sum_{r=1}^q r=pq\), hence at most \(4(1+2+3+4)=40\) zeros across all prefixes.

On each remaining interval a nontrivial combination has at most eight zeros~\cite[Lemma~2.3(b)]{gasull2020chebyshev}. Divide by the first function and differentiate. Each new prefix Wronskian of order \(r\) equals the old one of order \(r+1\) divided by the first function to power \(r+1\). Apply induction and Rolle's theorem. Including exceptional points gives at most \(41\cdot8+40=368\) zeros, so 369 distinct cutoffs suffice.
\end{proof}

\subsubsection{Localization at high levels}
Suppose distinct paths \(f_1,f_2\) as in Section~\ref{subsubsec:supp_energy_paths} give the same probabilities in Lemma~\ref{lem:supp_count}. By density, Lemma~\ref{lem:supp_voltage} and the identity theorem, the CDFs agree at all real levels. Piecewise analyticity makes \(D=\overline{\{t:f_1(t)\ne f_2(t)\}}\) a finite union of nondegenerate closed intervals. Since \(F(g_j\mid -v,f)=F(g_j\mid v,-f)\), reverse both signs if needed so \(H=\max_{t\in D}\max_i f_i(t)>0\).

Each maximizer \(s\) is an arrival, a stationary point or \(T_+\) for at least one path. At a boundary of a common piece, analytic continuation forces a derivative jump in at least one path. Each path has at most one such point of height \(H\). Thus there are at most two locations, only one for a shared maximum in \(\operatorname{int}D\) or at \(T_+\).

Use the same noise path \(Z\) for both signals and set \(v=H+u\) as \(u\to\infty\). Put \(d_i=H-f_i\), omitting \(i\) for either path. For intervals \(I\subseteq\mathcal T\) and nonnegative measurable \(a\),
\begin{equation}
\begin{aligned}
 &\Exp\sum_{\substack{t\in I\\ f(t)+Z(t)=v}} a(t,Z)\\
 &=\int_I\varphi(u+d(t))\Exp\bigl[|f'(t)+Z'(t)|\\
 &\qquad\qquad{}\times a(t,Z)\mid Z(t)=u+d(t)\bigr]\,\mathrm dt .
\end{aligned}
\label{eq:supp_weighted_roots}
\end{equation}
Fix \(Z_*=Z-\chi_0G_0\). At a root, \(G_0=(v-f(t)-Z_*(t))/\chi_0(t)\), with absolute Jacobian \(|f'+Z'|/\chi_0\). Integrating the normal density on each monotone piece and averaging over \(Z_*\) gives~\eqref{eq:supp_weighted_roots} (cf.~\cite[Prop.~6.1]{mathis2024expectation}) with the Gaussian regression law. For unit weight, independence of \(Z(t),Z'(t)\) gives the conditional factor \(\psi(f'(t))\), where \(\psi(p)=\Exp|p+Z'(t)|\), \(Z'(t)\sim\mathcal N(0,\ell_\eta^{-2})\).

Choose disjoint intervals \(I_s\) centered at \(s\), truncated at \(T_+\), with no other partition points or boundaries of \(D\). Take them small enough that \(\chi_0''(x-t)\le-2c_1\) for \(x,t\in I_s\), where \(c_1=1/(8\ell_\eta^2)\). Let \(N_s\) count both paths' roots in \(I_s\cap D\). Let \(\mathcal G_s\) require both noisy paths to lie below \(v\) at endpoints of \(I_s\) other than \(s\), their second derivatives to be \(\le-c_1u\) on each smooth side, and \(|Z'|\le\sqrt u\) at all counted roots. Then
\[
 \Exp[N_s\ind_{\mathcal G_s^c}]\le C\varphi(u)e^{-cu}.
\]
Outside the half-radius intervals on \(D\), \(d\) is bounded below by a positive constant, so~\eqref{eq:supp_weighted_roots} gives this bound even without the indicator. At an inner root \(t\in D\), regression gives
\[
 Z(x)=(u+d(t))\chi_0(x-t)+Z_t^\perp(x).
\]
The series bound gives uniform Gaussian tails for \(\|Z_t^\perp\|_{C^2}\). Thus curvature fails with conditional probability \(O(e^{-cu^2})\). For fixed \(\varepsilon>0\), \(\chi_0(x-t)\) is bounded away from one on \(|x-t|\ge\varepsilon\), so the same bound applies to either path reaching \(v\) there. This covers the outer endpoints and roots outside \(I_s\). Independently of \(Z(t)\), \(\Prob(|Z'(t)|>\sqrt u)=O(e^{-cu})\). Cauchy--Schwarz in~\eqref{eq:supp_weighted_roots} bounds the expected number of exceptional roots by \(C\varphi(u)e^{-cu}\). Under the curvature bound, \(N_s\le8\) (two roots per path per side), so one derivative exception costs at most this factor.

Restrict \(B_j(f_i+Z-v)\) to roots in \(I_s\), including the common side, and write \(B_{i,j}(I_s)\). Without roots in \(D\) the products agree. Otherwise the estimates above localize all roots to one \(I_s\) up to the same error. Thus
\[
\begin{aligned}
 &F(g_j\mid v,f_1)-F(g_j\mid v,f_2)\\
 &=\sum_s\Exp[\ind_{\mathcal G_s}(B_{1,j}(I_s)-B_{2,j}(I_s))]\\
 &\quad+O(\varphi(u)e^{-cu}).
\end{aligned}
\]
We derive the leading terms of the CDF difference divided by \(\varphi(u)\), omitting exponentially small remainders.

\subsubsection{Interior maxima}
Let \(s\in\operatorname{int}D\), \(I_s\subset D\), and \(f(s)=H\). On \(\mathcal G_s\), \(f+Z\) is strongly concave since any slope jump at \(s\) is downward. Two roots, if present, bound an excursion \(I^+=(t_-,t_+)\) of length \(O(u^{-1/2})\) by the left tangent and curvature bound. For \(w=w_{g_j}\) their hit probability is
\[
 L_j(t_-)+L_j(t_+)+\tfrac12[w(t_+)-w(t_-)]^2 .
\]
Thus~\eqref{eq:supp_weighted_roots} gives the scaled expectation
\begin{equation}
 \int_{I_s}e^{-u d-d^2/2}L_j(t)\psi(f'(t))\,\mathrm dt
 +\frac{\Exp Q_j(I^+)}{\varphi(u)},
 \label{eq:supp_energy_pair}
\end{equation}
where \(Q_j\) is half the squared difference of the two \(w\) values, set to zero off \(\mathcal G_s\) or without an excursion. It is \(O(u^{-1})\) per pair. Each pair contributes two roots, so~\eqref{eq:supp_weighted_roots} and \(\inf_{I_s}L_j>0\) bound the second term by \(O(u^{-1})\) times the integral. A path below \(H\) at \(s\) contributes exponentially little for small \(I_s\).

If \(f_1(s)=f_2(s)=H\), write \(I_i^+\) for the excursions, empty if absent. On \(\mathcal G_s\), \(|Q_j(I_1^+)-Q_j(I_2^+)|\le Cu^{-1/2}|I_1^+\triangle I_2^+|\) by the Lipschitz bound on \(w\) and endpoint displacement for overlapping intervals, or squared lengths for disjoint ones. For \(t\in I_s\), the unconditional probability that exactly one noisy path exceeds \(v\) is
\[
 |\Phi(u+d_1)-\Phi(u+d_2)|
 \le\varphi(u)|f_1-f_2|e^{-u\min(d_1,d_2)}.
\]
Integrating this bound gives
\begin{equation}
\begin{aligned}
 \frac{|\Exp Q_j(I_1^+)-\Exp Q_j(I_2^+)|}{\varphi(u)}
 &\le \frac C{\sqrt u}\int_{I_s}|f_1-f_2|\\
 &\qquad{}\times e^{-u\min(d_1,d_2)}\,\mathrm dt .
\end{aligned}
\label{eq:supp_pair_error}
\end{equation}

At a smooth maximum set \(r=\operatorname{sgn}(t-s)\sqrt{d(t)}\). Nondegeneracy gives an analytic inverse \(t=s+\gamma(r)\) with \(\gamma'(0)>0\). The integral in~\eqref{eq:supp_energy_pair} becomes
\[
 \int e^{-ur^2-r^4/2}L_j(s+\gamma(r))\gamma'(r)
 \psi(2r/\gamma'(r))\,\mathrm dr
\]
on a small symmetric interval, with leading term \(\sqrt{\pi/u}\,L_j(s)\gamma'(0)\psi(0)\). By scaling, \(r^{2m}\) against \(e^{-ur^2}\) gives \(\Gamma(m+1/2)u^{-m-1/2}\), and \(r^m\) against \(e^{-ur}\) on the positive side gives \(m!u^{-m-1}\).

At a shared smooth maximum, the leading terms force \(\gamma_1'(0)=\gamma_2'(0)=a\). If \(\gamma_1-\gamma_2=cr^k+O(r^{k+1})\), \(c\ne0,\ k\ge2\), evenness and analyticity of \(\psi\) give the difference of the prefactors
\[
\begin{aligned}
 &kc\psi(0)L_j(s)r^{k-1}\\
 &\quad+[B_0 L_j(s)+(k+1)ca\psi(0)L_j'(s)]r^k
 +O(r^{k+1})
\end{aligned}
\]
with \(B_0\) independent of \(j\). For odd \(k\) integration gives order \(u^{-k/2}\), for even \(k\) order \(u^{-(k+1)/2}\) for some \(j\) by Lemma~\ref{lem:supp_separation}. Inversion and squaring give \(|f_1-f_2|=O(|t-s|^{k+1})\). Since \(d_i\ge c_0|t-s|^2\), \eqref{eq:supp_pair_error} is \(O(u^{-(k+3)/2})\), smaller in either case.

At a corner maximum use \(r=d(t)\) and the two analytic inverses \(t=s\pm \gamma_\pm(r)\), with \(a_\pm=\gamma_\pm'(0)>0\). For \(q>0\) put
\[
 B(q)=q\psi(1/q),\qquad B'(q)=2\ell_\eta^{-1}\varphi(\ell_\eta/q)>0.
\]
The integral now has the form
\[
 \int_0^\delta e^{-ur-r^2/2}
 \sum_{\epsilon=\pm1}L_j(s+\epsilon \gamma_\epsilon(r))
 B(\gamma_\epsilon'(r))\,\mathrm dr .
\]
The leading term \([B(a_+)+B(a_-)]L_j(s)/u\) separates corners from smooth maxima. At a shared corner maximum, \eqref{eq:supp_pair_error} is \(O(u^{-5/2})\) by linear growth of \(d_i\). Thus Lemma~\ref{lem:supp_separation} also identifies \(a_+B(a_+)-a_-B(a_-)\), the coefficient of \(L_j'(s)u^{-2}\). At fixed sum \(B(a_+)+B(a_-)\), increasing \(a_+\) decreases \(a_-\) and strictly increases this difference.

If the inverses first differ at order \(k\ge2\) with coefficients \(c_\pm\) in their differences, equality of the coefficients of \(L_j(s)r^{k-1}\) and \(L_j'(s)r^k\) requires
\[
 \begin{aligned}
 \sum_{\epsilon=\pm1} B'(a_\epsilon)c_\epsilon&=0,\\
 \sum_{\epsilon=\pm1}\epsilon[B(a_\epsilon)+ka_\epsilon B'(a_\epsilon)]c_\epsilon&=0 .
 \end{aligned}
\]
Since \(|f_1-f_2|=O(|t-s|^k)\), the bound in~\eqref{eq:supp_pair_error} is \(O(u^{-k-3/2})=o(u^{-k-1})\). The first equation requires opposite signs for nonzero \(c_\pm\), the second equal signs. Thus the analytic inverses in either case agree locally, contradicting \(s\in D\).

\subsubsection{Boundaries and completion of the identification proof}
Suppose the paths separate at \(s\) after agreeing on one side, or both attain \(H\) at \(T_+\). In distance \(x\) from \(s\) into \(D\), both decrease with nonzero initial slope. At a common boundary at least one path has an arrival and a smooth path inherits the common side's nonzero slope. At \(T_+\) use the endpoint condition. Order the paths locally so \(f_1>f_2\) for \(x>0\). The inverses \(x=\gamma_i(r)\) of \(r=d_i\) satisfy \(\gamma_1-\gamma_2=cr^k+O(r^{k+1})\), \(c>0,\ k\ge1\).

Let \(n_i\) count the roots of \(f_i+Z=v\) in \(I_s\) on the side where the paths differ. One-sided substitution in~\eqref{eq:supp_weighted_roots} with unit weight gives
\(\Exp(n_1-n_2)/\varphi(u)\sim C_*u^{-k}\), where
\[
 C_*=\begin{cases}
 B(\gamma_1'(0))-B(\gamma_2'(0)),&k=1,\\
 k!\,cB'(\gamma_1'(0)),&k>1 .
 \end{cases}
\]
On \(\mathcal G_s\) both counts are one if \(Z(s)>u\), otherwise each is zero or two almost surely. By nesting, almost surely \(E_u=\mathcal G_s\cap\{n_1\ne n_2\}\) equals \(\mathcal G_s\cap\{(n_1,n_2)=(2,0)\}\). Hence \(\Prob(E_u)\sim C_*\varphi(u)u^{-k}/2\), with \(C_*>0\). For equal counts, the symmetric difference length bounds total paired displacement. As in~\eqref{eq:supp_pair_error}, the scaled contribution is at most \(C\int_0^\delta x^k e^{-c_0ux}\,\mathrm dx=O(u^{-k-1})\).

Along a subsequence, let \(p_m\) be the limiting conditional probability of exactly \(m\) roots on the common side of \(I_s\) given \(E_u\), for \(m=0,1,2\). At \(T_+\), \(p_0=1\). These probabilities involve no jitter and are independent of \(j\). All roots tend to \(s\) in conditional probability by~\eqref{eq:supp_weighted_roots} away from \(s\) on \(D\) and the separation estimate for distant roots. Thus for \(w=w_{g_j}(s)\) the coefficient of \(u^{-k}\) is, up to sign,
\[
 \frac{C_*}{2}[1-(1-w)^2]\sum_{m=0}^2 p_m(1-w)^m .
\]
The sum accounts for no hit on the common side.

If only \(f\) attains \(H\) at \(T_+\), put \(a=1/|f'(T_+)|\) using the left derivative. The same substitution gives mean root count \(\sim B(a)\varphi(u)/u\). On \(\mathcal G_{T_+}\) there is one root for \(Z(T_+)>u\), otherwise zero or two almost surely. At the left endpoint of \(I_{T_+}\), \(f<H\), so the exceedance probability is \(O(\varphi(u)e^{-cu})\). By the exceptional root bound the one-root probability is therefore \(\sim1-\Phi(u)\sim\varphi(u)/u\). Subtracting it from the mean and halving gives the two-root probability to leading order, \(c_2\varphi(u)/u\), with \(c_2=(B(a)-1)/2\). As the roots concentrate at \(T_+\), the coefficient of \(u^{-1}\) is \(\pm\{w+c_2[1-(1-w)^2]\}\) for \(w=w_{g_j}(T_+)\).

\Needspace{14\baselineskip}
\begin{titledproof}{Conclusion of the proof of Lemma~\ref{lem:supp_count}}
Use one subsequence for all locations. At each remaining location, the leading term is a power of \(1/u\) times a polynomial in \(w_{g_j}(s)\) of degree at most four, vanishing at zero and of strict sign on \((0,1)\). Only the slowest decaying terms can cancel. With at most two locations, Lemma~\ref{lem:supp_separation} rules this out across all cutoffs. Hence \(f_1=f_2\).

Given the countably many CDF values, draw two independent copies of the inputs from their conditional law on the standard Borel space~\cite[Thm.~5.3]{kallenberg1997foundations}. Almost surely both satisfy Section~\ref{subsubsec:supp_energy_paths} and yield the same CDFs, hence identical paths and derivative jump counts. Thus \(K\) has zero conditional variance. Continuity follows from Lemma~\ref{lem:supp_voltage}.
\end{titledproof}

\Needspace{8\baselineskip}
\subsubsection{Comparison with the uniform threshold grid}
\begin{titledproof}{Completion of the proof of Theorem~\ref{thm:supp_energy_limit}}
Each block of \(2^m\) indices starting at a multiple of \(2^m\) gives all \(m\)-digit binary prefixes of \(x_j\). Its count in \([0,x)\) differs from \(2^m x\) by at most one. Split \(0,\ldots,N-1\) into such blocks in descending powers using the binary expansion of \(N\) and replace \(x_0=0\) by \(x_N\). The count is \(Nx+O(\ln N)\), equal to \(n-1\) at the \(n\)th smallest fraction \(x_{(n)}\). Thus uniformly in \(n\),
\[
 \delta_n=(V'_{(n)}-V_n)/s_\eta=O(N^{-1}\ln N),
\]
where \(V'_{(n)}=V(x_{(n)})\).
For \(m=\lceil\ln N\rceil\), translate the first \(2m+1\) coefficients of each \(Z=-\eta_n/s_\eta\) by \(-\delta_n\bm a_m\) as in Lemma~\ref{lem:supp_voltage}. The joint shift has length
\[
 a=\|\bm a_m\|\Bigl(\sum_n\delta_n^2\Bigr)^{1/2}
 =O(N^{-1/2}(\ln N)^{3/2}).
\]
Rotation reduces the shift to one standard normal coordinate, giving total variation \(2\Phi(a/2)-1\le a/\sqrt{2\pi}\). Adding independent inputs and mapping to \((K,\Xi)\) cannot increase it.

The shifted input differs from \(f+Z-V'_{(n)}/s_\eta\) by \(\delta_n(1-\chi_m)\). Since \(\chi_m\) is bounded in \(C^2\), Lemma~\ref{lem:supp_voltage} averaged over \(Y\) bounds the probability of any further change by \(C\|1-\chi_m\|_\infty\sum_n|\delta_n|\), smaller than any inverse power by the factorial bound. After relabeling, the uniform and nested laws \(P,Q\) of \((K,\Xi)\) satisfy \(d_{\mathrm{TV}}(P,Q)=O(N^{-1/2}(\ln N)^{3/2})\).

Truncate \(K\) at \(L=\ln N\). As an \(L^2\) distance, the square root of~\eqref{eq:supp_energy_loss} changes by at most \(\|(K-L)_+\|_2\), smaller than any inverse power by Poisson exponential moments. Both risks are bounded by \(\Exp K^2\). For \(\ell_b=((K\wedge L)-b(\Xi))^2\) restrict to \(0\le b\le L\). Then
\[
\begin{aligned}
 |\inf_b\Exp_P\ell_b-\inf_b\Exp_Q\ell_b|
 &\le\sup_b|\Exp_P\ell_b-\Exp_Q\ell_b|\\
 &\le L^2d_{\mathrm{TV}}(P,Q).
\end{aligned}
\]
By~\eqref{eq:supp_energy_loss} and~\eqref{eq:supp_trigger_error}, uniformly in the dead time,
\[
 |\mathcal J_R-\mathcal J_N^{\mathrm{nest}}|=O(N^{-1/2}(\ln N)^{7/2}).
\]

Fix nondegenerate closed intervals \(I_0,I_1\subset(t_0,T_+]\) with \(\max I_0<\min I_1\) and \(\max I_1=T_+\). Put \(u_N=\sqrt{\ln\ln N}\), \(k=\lceil C_1\sqrt{\ln N}/u_N\rceil\). Let \(E_0\) require \(k\) arrivals in \(I_0\), none elsewhere in \(\mathcal T\), and each response above \(Au_N\) throughout \(I_1\). For \(u=t-s\), \(s\in I_0,t\in I_1\), the first Gaussian coefficient \(s_h h(u)e^{-u^2/(2\ell_h^2)}\) has positive minimum. Taking its normal variable above a large multiple of \(u_N\) and bounding the independent remainder with fixed positive probability gives probability at least \(e^{-Cu_N^2}\) per response.

For \(E_1\), retain the conditions on the \(k\) arrivals in \(I_0\) and their responses. Require exactly one further arrival in \(I_1\) and none elsewhere in \(\mathcal T\), with the additional response bounded in absolute value by \(B\) on \([0,|I_1|]\). By continuity this bound holds with probability \(p_+>0\) for large \(B\). Independent increments give \(\Prob(E_1)=\Prob(E_0)p_+\int_{I_1}\lambda_{\bm\theta}(t)\,\mathrm dt\). Both intensity integrals are positive and \(k\ln k+ku_N^2=O(\sqrt{\ln N\,\ln\ln N})\), so
\[
 \min_i\Prob(E_i)\ge c\,\frac{c_0^k}{k!}e^{-Cku_N^2}
 \ge e^{-C_2\sqrt{\ln N\,\ln\ln N}}.
\]
Couple the laws given \(E_0,E_1\) using the same arrivals and responses in \(I_0\) and the same threshold noise paths and jitter draws in both realizations. With probability \(1-o(1)\), \(\max_n\|\eta_n\|_\infty\le C\sqrt{\ln N}\) by the series bound. For \(C_1>C/A\), eventually \(Aku_N-B>V_++C\sqrt{\ln N}\). The signals then exceed every noisy threshold throughout \(I_1\) and agree earlier. Thus records coincide for every positive dead time while counts differ by one. Since \((k-b)^2+(k+1-b)^2\ge1/2\), \eqref{eq:supp_energy_loss} gives
\[
 M-\mathcal J\ge\tfrac12(1-o(1))\min_i\Prob(E_i).
\]
By~\eqref{eq:supp_trigger_error}, \(M-\mathcal J_R\ge e^{-C\sqrt{\ln N\,\ln\ln N}}\) eventually, uniformly in the dead time. Hence
\[
 \frac{|\mathcal J_R-\mathcal J_N^{\mathrm{nest}}|}{M-\mathcal J_R}
 \le N^{-1/2}(\ln N)^{7/2}e^{C\sqrt{\ln N\,\ln\ln N}}\to0.
\]
Put \(x=\mathcal J_R/M,\ y=\mathcal J_N^{\mathrm{nest}}/M\). Both tend uniformly to one. Since \(1-x\sim1-y\), \(\mathrm{ER}_N-\mathrm{ER}_K\sim\mathrm{ER}_K(1-x)/2\sim\mathrm{ER}_K(1-y)/2\). As \(\sqrt{\ln N\,\ln\ln N}=o(\ln N)\), the lower bound gives the rate in Theorem~\ref{thm:supp_energy_limit}(\ref{part:supp_energy_limit}), and~\eqref{eq:supp_energy_rep} follows from
\[
 \frac{|x^{-1/2}-y^{-1/2}|}{x^{-1/2}-1}
 =\frac{|x-y|}{1-x}\frac{1+\sqrt x}{\sqrt y(\sqrt x+\sqrt y)}
 \to0.\qedhere
\]
\end{titledproof}